\pdfoutput=1
\documentclass[10pt]{article}
\usepackage{arxiv}
\usepackage[utf8]{inputenc}
\usepackage[T1]{fontenc}
\usepackage{amsmath}
\usepackage{stix}
\usepackage{bm}
\allowdisplaybreaks
\usepackage[authoryear,round]{natbib}
\usepackage{graphicx}
\graphicspath{{./}}
\usepackage{booktabs}
\usepackage{float}
\usepackage{placeins}
\usepackage{needspace}
\usepackage{microtype}
\usepackage[font=small,labelfont=bf,labelsep=period]{caption}
\usepackage[svgnames,dvipsnames]{xcolor}
\usepackage[colorlinks=true,linkcolor=DarkSlateGrey,citecolor=DarkSlateGrey,urlcolor=DarkSlateGrey]{hyperref}
\usepackage{orcidlink}
\hypersetup{pdftitle={Directional attenuation of mechanism fields in quadrilateral kirigami}, pdfauthor={Xuwei Sun et al.}}

\renewcommand{\topfraction}{0.99}
\renewcommand{\textfraction}{0.01}
\renewcommand{\floatpagefraction}{0.95}

\renewcommand{\headeright}{A Preprint}
\renewcommand{\undertitle}{A Preprint}
\renewcommand{\shorttitle}{Directional attenuation of mechanism fields in quadrilateral kirigami}
\title{Directional attenuation of mechanism fields in quadrilateral kirigami}
\date{\today}
\author{%
\begin{minipage}{0.96\textwidth}\centering
{\normalsize\bfseries
Xuwei Sun$^{1}$\orcidlink{0009-0001-6363-3070}, Yangkun Du$^{1,*}$\orcidlink{0000-0001-6868-4646}, Yang Ye$^{2,*}$, Jian Li$^{3,4}$, Lizichen Chen$^{1}$, Yafei Wang$^{5}$, and Weiqiu Chen$^{1,6,*}$\endgraf}
\vspace{6pt}
{\footnotesize\normalfont\itshape
\resizebox{\linewidth}{\height}{%
\begin{tabular}{@{}c@{}}
$^{1}$State Key Laboratory of Fluid Power and Mechatronic Systems, Department of Engineering Mechanics, Zhejiang University, Hangzhou 310027, China\\
$^{2}$Instabilities Lab, University of Trento, Italy\\
$^{3}$School of Mathematical Science, University of Science and Technology of China, Hefei 230026, China\\
$^{4}$Suzhou Institute for Advanced Research, University of Science and Technology of China, Suzhou 215123, China\\
$^{5}$Center for Composite Materials and Structure, Harbin Institute of Technology, Harbin 150001, China\\
$^{6}$School of Mathematical and Statistical Sciences, University of Galway, Galway, Ireland
\end{tabular}%
}\endgraf}
\vspace{4pt}
{\footnotesize\normalfont
\resizebox{\linewidth}{\height}{%
$^{*}$Corresponding authors: \href{mailto:yangkundu@zju.edu.cn}{yangkundu@zju.edu.cn}, \href{mailto:duyangkunzju@gmail.com}{duyangkunzju@gmail.com} (Y. Du); \href{mailto:yang.ye@unitn.it}{yang.ye@unitn.it} (Y. Ye); \href{mailto:chenwq@zju.edu.cn}{chenwq@zju.edu.cn} (W. Chen).%
}\endgraf}
\end{minipage}%
}

\begin{document}
\maketitle

\begin{abstract}
Finite connection stiffness turns the rotational mechanism of quadrilateral kirigami into a bulk soft mode that decays away from local loads. Classical homogenization eliminates this mode and cannot predict its directional decay from cell geometry and beam elasticity. Here we formulate a second-order asymptotic homogenization theory for periodic quadrilateral Timoshenko beam networks that retains the panel rotation amplitude as an independent field. We then obtain closed-form directional attenuation lengths from the balance of local restoring and gradient stiffnesses, and verify them with discrete beam simulations. For the square cell, the decay length depends only on member stiffness ratios and grows as relative bending or shear stiffness decreases. In rectangular and general quadrilateral cells, we find that neighbor coupling produces only mild elliptic anisotropy when panel rotation decouples from macroscopic strain. In contrast, when uniform rotation stretches one axis and contracts the other, macroscopic relaxation strongly softens two preferred directions and creates sharp star-shaped anisotropy. Finally, for finite strips driven at their ends, we show how boundary inputs can shape, steer, shield, or focus the interior rotation field.
\end{abstract}


\section{Introduction}\label{sec:intro}

Unlike conventional materials, mechanical metamaterials achieve programmable macroscopic properties mainly from their internal architecture. In particular, kirigami sheets use periodic cuts to divide a thin plate into stiff panels and compliant connections, which allow coordinated panel rotation with little stretching \citep{Coulais2018,Zheng2022,Zheng2023}. They are therefore widely used in deployable aerospace structures \citep{Wang2022}, soft robotic actuators \citep{Tang2019}, and flexible sensors \citep{Mao2024}. However, these applications place different demands on how far a local rotational load spreads into the sheet. For example, soft actuators often need a local input to transmit panel rotation across many unit cells along a chosen direction \citep{Coulais2018}. On the other hand, stretchable tactile sensors rely on compliant connections to absorb strain so that sensing islands remain nearly undisturbed \citep{Mao2024}. To meet these diverse demands, we need to understand the quantitative relation between unit-cell geometry, connection stiffness, and the directional decay of panel rotation \citep{Coulais2018,Zheng2023}.

\begin{figure}[t]
\centering
\includegraphics[width=\linewidth]{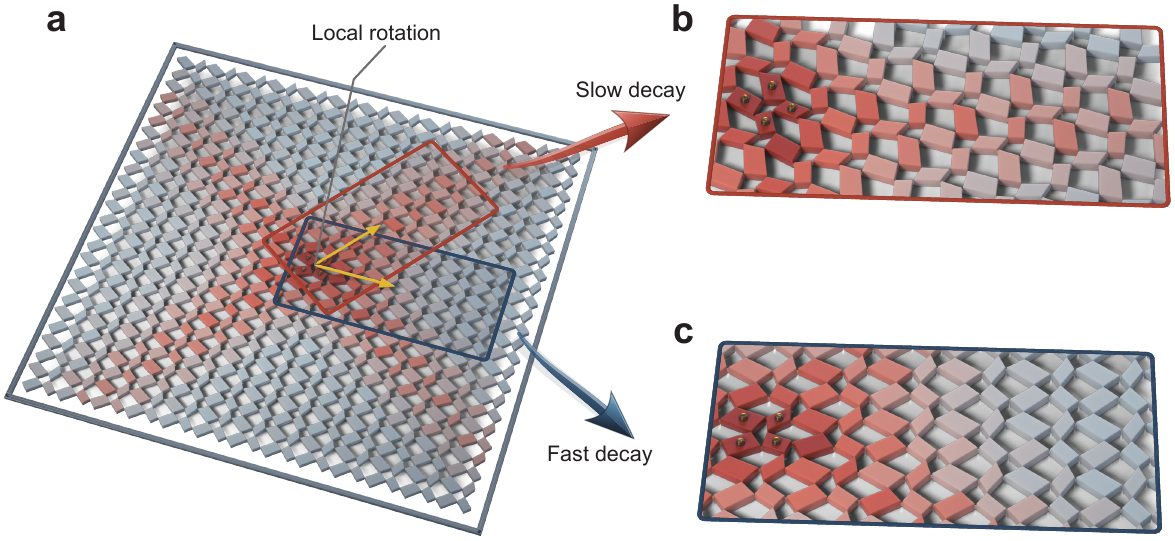}
\caption{Schematic of directional mechanism attenuation.
(a) Kirigami sheet under a localized rotational input, with gold arrows marking two propagation directions; panel color indicates rotation amplitude, from dark red (large) to blue-grey (small).
(b,c) Enlarged views of the highlighted regions.}
\label{fig:mechanism_response}
\end{figure}

Ideal hinged models cannot explain this directional decay. In kirigami with frictionless hinges, compatible panel rotations form zero-energy mechanisms that extend uniformly across the sheet \citep{Zheng2022,Czajkowski2022}. However, finite bending and shear stiffness in real kirigami gives this rotation a small restoring energy and turns it into a bulk soft mode when the connections are compliant \citep{Coulais2018,Audoly2026}. Moreover, neighboring cells cannot rotate independently, because spatial gradients in rotation amplitude must be accommodated by compatible elastic deformation of the surrounding lattice \citep{Zheng2023}. Figure~\ref{fig:mechanism_response} illustrates this competition and shows slower and faster decay along two directions around a localized rotational load. A single soft cell therefore cannot predict how far panel rotation spreads, and the directional attenuation length depends on the equilibrium of cell rotations and macroscopic deformation. In this context, we ask how beam stiffness ratios and cell geometry set the attenuation length and directional anisotropy. We also examine how these rules can guide interior field control through graded elasticity, cell geometry, and boundary actuation.

Existing studies address this problem from two separate perspectives. On the kinematic and continuum side, models of kirigami show that competition between soft rotation and elastic accommodation produces characteristic decay lengths and boundary programmability \citep{Coulais2018}. Geometric compatibility further determines whether slit actuation persists or decays \citep{Zheng2022}. Other continuum theories show how the auxetic or non-auxetic geometry controls whether soft modes stay localized near boundaries or extend into the bulk \citep{Rocklin2017,Czajkowski2022,Czajkowski2024}. Generalized continuum models also add local and gradient energies, but their coefficients are introduced phenomenologically \citep{Zheng2023}. On the micromechanical side, classical cellular solid theories derive effective local stiffness directly from cell geometry \citep{Gibson1997,Deshpande2001}. However, they eliminate internal motions and cannot resolve spatially varying mechanism fields. To connect these two perspectives, we need to derive both local restoring and gradient stiffnesses directly from the unit-cell structure.

Asymptotic homogenization provides this connection and derives effective local moduli, second-order gradient energies, and slowly varying properties directly for elastic beam networks \citep{Audoly2023,Ye2024}. Standard cell relaxation absorbs internal motions into an effective local stiffness and eliminates their amplitudes. When a soft mode extends across many cells, keeping its amplitude as an independent field allows us to describe its excitation and spatial variation directly, as in micromorphic and microtwist theories \citep{Mindlin1964,Eringen1966,Rokos2019,Nassar2020}. Recently, \citet{Audoly2026} formulated a general asymptotic homogenization framework that retains microscopic mechanism amplitudes, includes macroscopic strain coupling and gradient energies, and covers both internal and deploying mechanisms. However, this framework has not yet been used to predict how unit-cell geometry and beam elasticity govern directional attenuation lengths, or to control interior mechanism fields in finite kirigami sheets.

Here we model periodic quadrilateral kirigami-inspired structures as a Timoshenko beam network to capture nearly rigid panel rotation with finite bending and shear stiffness at the connections. Through second-order asymptotic homogenization, we keep the panel rotation amplitude as an independent macroscopic field and obtain closed-form directional attenuation lengths directly from the cell energy. For the square cell, we obtain an explicit decay law that shows how shear compliance widens the valid range of the continuum model. For spatially graded strips, we find that varying Young's modulus alone leaves the local attenuation length unchanged, whereas varying the bending-to-axial stiffness ratio tunes it and lowers the rotation peaks. Moreover, we study both rectangular and general quadrilateral cell families to separate two sources of directional anisotropy. When panel rotation decouples from macroscopic strain, neighbor coupling produces only mild elliptic anisotropy. When uniform rotation stretches one axis and contracts the other, macroscopic relaxation keeps two directions soft while the other directions become much stiffer, which leads to sharp star-shaped anisotropy. Finally, for finite strips driven at their ends, we show how boundary inputs can shape, steer, shield, or focus the interior rotation field, and we verify these designs against discrete beam network simulations.

This paper is organized as follows. In Section~\ref{sec2}, we formulate the unit-cell kinematics and conditional local elastic energy. Section~\ref{sec3} derives the gradient energy and directional attenuation lengths. In Section~\ref{sec4}, we test the continuum predictions against finite element simulations across beam elasticity, cell geometry, and boundary control. Finally, in Section~\ref{sec5}, we summarize the main conclusions and limitations, while supporting derivations, numerical details, and nonperiodic layout benchmarks are provided in the Supplementary Material.

\section{Cell kinematics and local elastic energy}\label{sec2}

\subsection{Cell kinematics and ordinary homogenization}\label{sec:cell-kinematics}

\begin{figure}[!htbp]
\centering
\includegraphics[width=\linewidth]{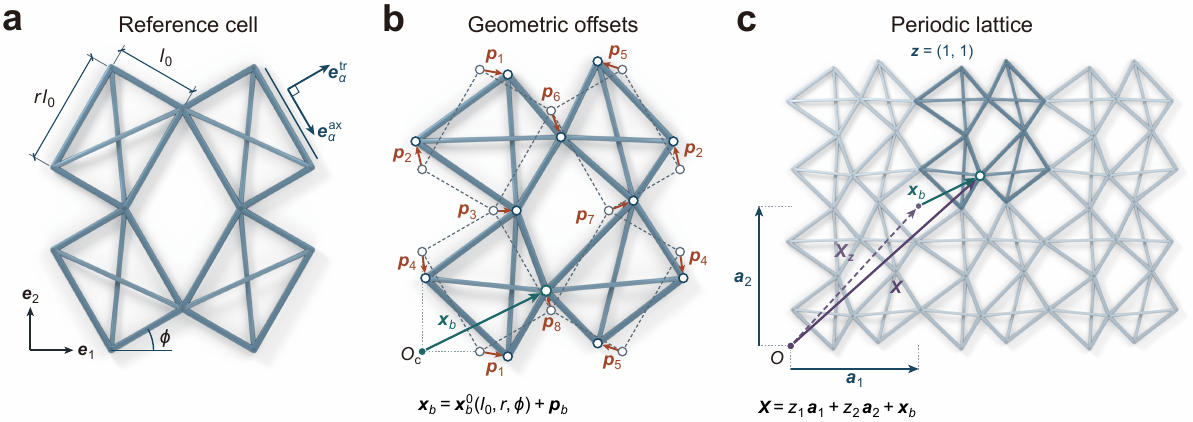}
\caption{Geometry and coordinates of the quadrilateral kirigami network.
(a) Rectangular reference cell with global and beam-local frames.
(b) Periodic hinge offsets $\boldsymbol p_b$ from the dashed reference cell.
(c) Periodic lattice tiling with highlighted cell $\boldsymbol z=(1,1)$. Internal panel diagonals cross without connection.}
\label{fig:geometry}
\end{figure}

We consider a periodic kirigami-inspired beam network made of quadrilateral panels, where each unit cell consists of four panels in a $2\times2$ arrangement (Fig.~\ref{fig:geometry}). The beams are rigidly connected at the corner nodes, while the two diagonals inside each panel cross without connection. The cell contains eight Bravais node classes, indexed by $b=1,\ldots,8$, and twenty-four prototype members, indexed by $\alpha=1,\ldots,24$. Each node carries two in-plane translations and one beam cross-section rotation. Nodal translations are expressed in a fixed global frame $\{\boldsymbol e_1,\boldsymbol e_2\}$, whereas the axial and transverse displacements of member $\alpha$ are expressed in a local frame $\{\boldsymbol e_\alpha^{\mathrm{ax}},\boldsymbol e_\alpha^{\mathrm{tr}}\}$, with $\boldsymbol e_\alpha^{\mathrm{ax}}$ along its reference axis.

For lattice vectors $\boldsymbol a_1,\boldsymbol a_2$ (see Fig.~\ref{fig:geometry}), the reference position of node $b$ in cell $\boldsymbol z=(z_1,z_2)\in\mathbb Z^2$ is
\begin{equation}\label{eq:1}
\boldsymbol X
=z_1\boldsymbol a_1+z_2\boldsymbol a_2+\boldsymbol x_b,
\qquad
\boldsymbol x_b=\boldsymbol x_b^0(l_0,r,\phi)+\boldsymbol p_b,
\end{equation}
where $\boldsymbol x_b^0$ describes the rectangular reference family with panel dimensions $l_0$ and $rl_0$ and configuration angle $\phi$; the periodic perturbations $\boldsymbol p_b$ generate the quadrilateral cells. Let $L$ be the macroscopic length scale over which the continuum fields vary, with scale-separation ratio $\eta=l_0/L\ll1$. For each node class $b$, the displacement $\boldsymbol u_b(\boldsymbol X)$ and cross-section rotation $\psi_b(\boldsymbol X)$ can be decomposed into a slow macroscopic part and a cell-scale fluctuation as
\begin{equation}\label{eq:7}
\boldsymbol u_b(\boldsymbol X)
=\overline{\boldsymbol u}(\boldsymbol X)+l_0\widehat{\boldsymbol u}_b(\boldsymbol X),
\qquad
\psi_b(\boldsymbol X)
=\overline\psi(\boldsymbol X)+\widehat\psi_b(\boldsymbol X),
\end{equation}
where $\overline{\boldsymbol u}$ and $\overline\psi$ are the macroscopic displacement and rotation, and $\widehat{\boldsymbol u}_b$ and $\widehat\psi_b$ are the corresponding microscopic fluctuations. The translation $\widehat{\boldsymbol u}_b$ is normalized by $l_0$, so that $l_0\widehat{\boldsymbol u}_b$ has the dimension of length. A comma in a subscript denotes differentiation with respect to $\boldsymbol X$. The macroscopic strain and rotation are
\begin{equation}\label{eq:macro-strain-rotation}
\varepsilon_{ij}=\frac12(\overline u_{i,j}+\overline u_{j,i}),
\qquad
\overline\psi=\frac12(\overline u_{2,1}-\overline u_{1,2}).
\end{equation}
We collect the macroscopic strain in Mandel representation and the microscopic degrees of freedom as
\begin{equation}\label{eq:hy}
\boldsymbol h=(\varepsilon_{11},\varepsilon_{22},\sqrt2\varepsilon_{12})^{\mathsf T},
\qquad
\boldsymbol y=(\widehat{\boldsymbol u}_1^{\mathsf T},\widehat\psi_1,\ldots,\widehat{\boldsymbol u}_8^{\mathsf T},\widehat\psi_8)^{\mathsf T}.
\end{equation}
We impose zero mean translation through the linear constraint
\begin{equation}\label{eq:zero-mean}
\mathbb Q\boldsymbol y=\boldsymbol0,
\qquad
\mathbb Q\in\mathbb R^{2\times24},
\end{equation}
where the operator $\mathbb Q$ enforces $\sum_{b=1}^{8}\widehat{\boldsymbol u}_b=\boldsymbol0$ and fixes the translational decomposition. For member $\alpha$, let $s\in[0,\ell_\alpha]$ measure distance along its reference axis. Its axial displacement, transverse displacement, and cross-section rotation are $u_\alpha(s)$, $v_\alpha(s)$, and $\psi_\alpha(s)$. The Timoshenko strains $\boldsymbol E_\alpha$ and section stiffness $\boldsymbol S_\alpha$ are
\begin{equation}\label{eq:member-constitutive}
\boldsymbol E_\alpha=(u_\alpha',\ \psi_\alpha',\ v_\alpha'-\psi_\alpha)^{\mathsf T},
\qquad
\boldsymbol S_\alpha=\operatorname{diag}(EA,EI,\kappa_sGA),
\end{equation}
where primes denote differentiation with respect to $s$, $E$ and $G$ are the Young's and shear moduli, $A$ and $I$ are the cross-sectional area and second moment of area, and $\kappa_s$ is the shear correction factor. Hence, the resulting cell energy per unit area is
\begin{equation}\label{eq:4}
W=\frac1{2|\Omega_c|}\sum_{\alpha=1}^{24}
\int_0^{\ell_\alpha}
\boldsymbol E_\alpha^{\mathsf T}\boldsymbol S_\alpha\boldsymbol E_\alpha\,\mathrm ds,
\end{equation}
where $|\Omega_c|=|\det(\boldsymbol a_1,\boldsymbol a_2)|$ is the cell area.

In the scale of one representative cell, the macroscopic strain $\boldsymbol h$ is taken as uniform, or equivalently, the macroscopic displacement is at most linear across the cell. The macroscopic displacement at the endpoints of member $\alpha$ is, therefore, determined linearly by $\boldsymbol h$, and the microscopic fluctuations at those endpoints are determined by $\boldsymbol y$. The exact Timoshenko solution then gives the member strain at any section $s$ as
\begin{equation}\label{eq:leading-member-strain}
\boldsymbol E_\alpha(s)=\mathbb L_{h\alpha}(s)\,\boldsymbol h+\mathbb L_{y\alpha}(s)\,\boldsymbol y,
\end{equation}
where $\mathbb L_{h\alpha}(s)$ and $\mathbb L_{y\alpha}(s)$ map the macroscopic strain and microscopic variables to member strains. They depend on the reference geometry and on the dimensionless member shear parameter $\Phi_\alpha=12EI/(\kappa_sGA\,\ell_\alpha^2)$ through exact static Timoshenko beam equilibrium (Supplementary Material, Section~\ref{sm:S1.1}).

For a partitioned matrix $\boldsymbol A$, we write $[\boldsymbol A]^{ab}$ for the block with row group $a$ and column group $b$. For a grouped vector $\boldsymbol v$, $[\boldsymbol v]^a$ selects group $a$. Substituting the member strains into the cell energy gives the stiffness $\boldsymbol K$ on the grouped variables $(\boldsymbol h,\boldsymbol y)$,
\begin{equation}\label{eq:12}
W(\boldsymbol h,\boldsymbol y)
=\frac12
\begin{pmatrix}\boldsymbol h\\\boldsymbol y\end{pmatrix}^{\mathsf T}
\boldsymbol K
\begin{pmatrix}\boldsymbol h\\\boldsymbol y\end{pmatrix},
\qquad
\boldsymbol K=\begin{pmatrix}
[\boldsymbol K]^{hh}&[\boldsymbol K]^{hy}\\
[\boldsymbol K]^{yh}&[\boldsymbol K]^{yy}
\end{pmatrix},
\end{equation}
where $[\boldsymbol K]^{hh}$ is the strain stiffness at fixed microscopic state, $\boldsymbol K_{\mathrm{mic}}=[\boldsymbol K]^{yy}$ is the microscopic stiffness, and $[\boldsymbol K]^{yh}=([\boldsymbol K]^{hy})^{\mathsf T}$ couples the internal motion to the macroscopic strain. The blocks follow from the same member energies,
\begin{equation}\label{eq:13}
[\boldsymbol K]^{ab}
=\frac{1}{|\Omega_c|}\sum_{\alpha=1}^{24}\int_0^{\ell_\alpha}
\mathbb L_{a\alpha}^{\mathsf T}\boldsymbol S_\alpha\mathbb L_{b\alpha}\,\mathrm ds,
\qquad a,b\in\{h,y\}.
\end{equation}

At fixed macroscopic strain $\boldsymbol h$, the ordinary cell energy is
\begin{equation}\label{eq:ordinary-minimum}
W(\boldsymbol h)
=\min_{\boldsymbol y\in\ker\mathbb Q}W(\boldsymbol h,\boldsymbol y).
\end{equation}

We assume that $\boldsymbol K_{\mathrm{mic}}$ is positive definite on $\ker\mathbb Q$. The unique minimizing state $\boldsymbol y$ then satisfies
\begin{equation}\label{eq:ordinary-stationarity}
(\delta\boldsymbol y)^{\mathsf T}\bigl(\boldsymbol K_{\mathrm{mic}}\boldsymbol y+[\boldsymbol K]^{yh}\boldsymbol h\bigr)=0,
\qquad
\forall\,\delta\boldsymbol y\in\ker\mathbb Q.
\end{equation}

The equilibrium state depends linearly on $\boldsymbol h$,
\begin{equation}\label{eq:ordinary-response}
\boldsymbol y=\mathbb Y^{(\mathbb Q)}\boldsymbol h,
\end{equation}
where the superscript $(\mathbb Q)$ labels ordinary relaxation on $\ker\mathbb Q$. The response map $\mathbb Y^{(\mathbb Q)}$ is represented by a constant $24\times3$ matrix whose columns lie in $\ker\mathbb Q$. Evaluating the cell energy at this state gives
\begin{equation}\label{eq:relaxed}
W(\boldsymbol h)=\frac12\boldsymbol h^{\mathsf T}\boldsymbol K_\mathrm{loc}^{(h)}\boldsymbol h,
\qquad \boldsymbol K_\mathrm{loc}^{(h)}=[\boldsymbol K]^{hh}+[\boldsymbol K]^{hy}\mathbb Y^{(\mathbb Q)}.
\end{equation}

Thus, condensing the cell-scale fluctuation $\boldsymbol y$ onto the macroscopic strain $\boldsymbol h$ determines the local energy density $W(\boldsymbol h)$ and effective stiffness $\boldsymbol K_\mathrm{loc}^{(h)}$ of a uniformly strained cell. This effective stiffness $\boldsymbol K_\mathrm{loc}^{(h)}$ contains two contributions. One is $[\boldsymbol K]^{hh}$, giving the energy $\tfrac12\boldsymbol h^{\mathsf T}[\boldsymbol K]^{hh}\boldsymbol h$ stored directly in the beams when the macroscopic strain $\boldsymbol h$ is applied while the internal state $\boldsymbol y$ is held frozen. The other is $[\boldsymbol K]^{hy}\mathbb Y^{(\mathbb Q)}$, giving the additional energy $\tfrac12\boldsymbol h^{\mathsf T}[\boldsymbol K]^{hy}\mathbb Y^{(\mathbb Q)}\boldsymbol h$ released by letting the internal motion $\boldsymbol y$ relax under that same strain.

\subsection{Mechanism amplitude and conditional homogenization}\label{sec:collective}

Ordinary homogenization determines the internal motion of each cell from its local strain $\boldsymbol h$ through Eq.~\eqref{eq:ordinary-response}. If the rotation amplitude varies between neighboring cells, compatibility of the beam network introduces an elastic cost that can compete with the weak local restoring energy. Following \citet{Audoly2026}, we retain this amplitude as an independent macroscopic field and relax the remaining internal degrees of freedom. For the quadrilateral beam cell, we derive the conditional energy at prescribed amplitude and use it to recover the ordinary cell response.

To identify the soft collective mode, we partition the microscopic stiffness $\boldsymbol K_{\mathrm{mic}}$ into nodal translations $\hat u$ and cross-section rotations $\hat\psi$. Pure cross-section rotations lie in $\ker\mathbb Q$, so the positive definiteness assumed in Section~\ref{sec:cell-kinematics} also holds for $[\boldsymbol K_{\mathrm{mic}}]^{\hat\psi\hat\psi}$. Eliminating rotations at fixed translations gives the condensed stiffness $\widetilde{\boldsymbol K}^{(\hat u)}$,
\begin{equation}\label{eq:kred}
\boldsymbol K_{\mathrm{mic}}
=\begin{pmatrix}
[\boldsymbol K_{\mathrm{mic}}]^{\hat u\hat u}&[\boldsymbol K_{\mathrm{mic}}]^{\hat u\hat\psi}\\
[\boldsymbol K_{\mathrm{mic}}]^{\hat\psi\hat u}&[\boldsymbol K_{\mathrm{mic}}]^{\hat\psi\hat\psi}
\end{pmatrix},
\qquad
\widetilde{\boldsymbol K}^{(\hat u)}
=[\boldsymbol K_{\mathrm{mic}}]^{\hat u\hat u}
-[\boldsymbol K_{\mathrm{mic}}]^{\hat u\hat\psi}([\boldsymbol K_{\mathrm{mic}}]^{\hat\psi\hat\psi})^{-1}
 [\boldsymbol K_{\mathrm{mic}}]^{\hat\psi\hat u}.
\end{equation}
Let the orthonormal columns of $\boldsymbol N_u$ span the zero-mean translation subspace $\sum_{b=1}^{8}\widehat{\boldsymbol u}_b=\boldsymbol0$. The eigenpairs of the condensed stiffness on this subspace satisfy
\begin{equation}\label{eq:kspectrum}
\boldsymbol N_u^{\mathsf T}\widetilde{\boldsymbol K}^{(\hat u)}\boldsymbol N_u\boldsymbol v_a
=\lambda_a\boldsymbol v_a,
\qquad a=1,\ldots,14,
\qquad 0<\lambda_1\leq\cdots\leq\lambda_{14}.
\end{equation}
The positive spectrum follows from positive definiteness of $\boldsymbol K_{\mathrm{mic}}$ on $\ker\mathbb Q$. A single amplitude represents the soft motion when $\lambda_1\ll\lambda_2$ and the corresponding translational mode $\boldsymbol N_u\boldsymbol v_1$ closely follows the coordinated panel rotation. These conditions are verified for the Square cell and all four representative cells in Fig.~\ref{fig:general-anisotropy}a, with $\lambda_1/\lambda_2\le 0.0105$ at $\beta=10^{-3}$ and $\rho=1$.

We characterize the coordinated panel rotation by a reference motion $\boldsymbol m\in\mathbb R^{24}$ with zero beam cross-section rotations and zero mean translation ($\mathbb Q\boldsymbol m=\boldsymbol0$). For the square and rectangular families, this motion follows from the inextensible deployment kinematics. For general quadrilateral cells, we use the lowest zero-mean translational mode at fixed strain (strain-decoupled cells) or after minimizing Eq.~\eqref{eq:12} over uniform strain $\boldsymbol h$ prior to Eq.~\eqref{eq:kred} (strain-coupled cells). Numbering the four panels row by row, we fix the magnitude and sign of $\boldsymbol m$ by
\begin{equation}\label{eq:mnorm}
\frac14\sum_{\gamma=1}^{4}s_\gamma\,\omega_\gamma(\boldsymbol m)=1,
\qquad
(s_1,s_2,s_3,s_4)=(1,-1,-1,1).
\end{equation}
Here $\omega_\gamma(\boldsymbol m)$ is the rotation of panel $\gamma$ induced by the nodal translations in the reference motion. The alternating signs align the contributions of neighboring panels, giving the reference motion unit amplitude. The conditional homogenization below applies unchanged to both internal and deploying mechanisms because the macroscopic strain $\boldsymbol h$ is retained explicitly and relaxed afterward under compatible equilibrium.

We prescribe the scalar slow field $\theta(\boldsymbol X)$ through the projection constraint $\boldsymbol m^{\mathsf T}\boldsymbol y=(\boldsymbol m^{\mathsf T}\boldsymbol m)\,\theta$ on the microscopic state. Together with the zero-mean constraint, this gives the admissible states at fixed $\theta$,
\begin{equation}\label{eq:T}
\boldsymbol y=\theta\boldsymbol m+\boldsymbol y_\perp,
\qquad \boldsymbol y_\perp\in\mathcal T,
\qquad
\mathcal T=\{\boldsymbol v\in\ker\mathbb Q:
\boldsymbol m^{\mathsf T}\boldsymbol v=0\}.
\end{equation}
Thus $\theta$ fixes the projection along $\boldsymbol m$, and the complementary motion can relax within $\mathcal T$. For prescribed $\boldsymbol q=(\boldsymbol h^{\mathsf T},\theta)^{\mathsf T}$, we minimize the cell energy in Eq.~\eqref{eq:12} over the complementary motion,
\begin{equation}\label{eq:Wloc}
W(\boldsymbol q)
=\min_{\boldsymbol y_\perp\in\mathcal T}
 W(\boldsymbol h,\theta\boldsymbol m+\boldsymbol y_\perp).
\end{equation}
Since $\boldsymbol K_{\mathrm{mic}}$ is positive definite on $\mathcal T$, the conditional equilibrium is unique. It satisfies
\begin{equation}\label{eq:cond}
(\delta\boldsymbol y_\perp)^{\mathsf T}
\bigl(\boldsymbol K_{\mathrm{mic}}\boldsymbol y+[\boldsymbol K]^{yh}\boldsymbol h\bigr)
=0,
\qquad \delta\boldsymbol y_\perp\in\mathcal T.
\end{equation}
Eliminating $\boldsymbol y_\perp$ gives
\begin{equation}\label{eq:reconstruction}
\boldsymbol y=\mathbb Y_h\boldsymbol h+\mathbb Z_\theta\theta,
\qquad \mathbb Y_h=-\mathbb V_T[\boldsymbol K]^{yh},
\qquad \mathbb Z_\theta=\boldsymbol m-\mathbb V_T\boldsymbol K_{\mathrm{mic}}\boldsymbol m,
\end{equation}
where $\mathbb V_T=\boldsymbol N_T(\boldsymbol N_T^{\mathsf T}\boldsymbol K_{\mathrm{mic}}\boldsymbol N_T)^{-1}\boldsymbol N_T^{\mathsf T}$ is the constrained inverse of $\boldsymbol K_{\mathrm{mic}}$ on $\mathcal T$ for any basis $\boldsymbol N_T\in\mathbb R^{24\times21}$ of $\mathcal T$.

Substituting Eq.~\eqref{eq:reconstruction} into Eq.~\eqref{eq:12} and using Eq.~\eqref{eq:cond} gives the conditional energy
\begin{equation}\label{eq:Wcoef}
W(\boldsymbol q)=\frac12\boldsymbol q^{\mathsf T}\boldsymbol K_\mathrm{loc}^{(q)}\boldsymbol q,
\qquad
\boldsymbol K_\mathrm{loc}^{(q)}
=\begin{pmatrix}
[\boldsymbol K]^{hh}+[\boldsymbol K]^{hy}\mathbb Y_h & [\boldsymbol K]^{hy}\mathbb Z_\theta\\
\mathbb Z_\theta^{\mathsf T}[\boldsymbol K]^{yh} & \mathbb Z_\theta^{\mathsf T}\boldsymbol K_{\mathrm{mic}}\mathbb Z_\theta
\end{pmatrix}.
\end{equation}
The diagonal blocks give the strain stiffness at fixed amplitude and the amplitude restoring stiffness at fixed strain. The off-diagonal blocks couple strain and amplitude.

For every $\boldsymbol y\in\ker\mathbb Q$, the amplitude $\theta=\boldsymbol m^{\mathsf T}\boldsymbol y/(\boldsymbol m^{\mathsf T}\boldsymbol m)$ gives the decomposition in Eq.~\eqref{eq:T}. Letting $\theta$ relax at fixed $\boldsymbol h$ thus recovers the ordinary cell problem in Eq.~\eqref{eq:relaxed},
\begin{equation}\label{eq:ordinary-stiffness-recovery}
W(\boldsymbol h)
=\min_\theta W(\boldsymbol q)
=\min_{\mathbb Q\boldsymbol y=\boldsymbol0}W(\boldsymbol h,\boldsymbol y)
=\frac12\boldsymbol h^{\mathsf T}\boldsymbol K_\mathrm{loc}^{(h)}\boldsymbol h.
\end{equation}

\section{Directional attenuation of the mechanism amplitude}\label{sec3}

The conditional energy $W(\boldsymbol q)$ in Section~\ref{sec:collective} describes the cell response when the strain and mechanism amplitude are locally uniform. Spatial variation of these fields creates additional beam strains. In particular, different rotation amplitudes in neighboring cells deform the connecting beam network. We derive the resulting gradient energy and use it to determine the directional attenuation length.

\subsection{Spatial coupling and gradient energy}\label{sec3:spatial}

We expand the microscopic state about the local equilibrium of Section~\ref{sec:collective} to find how spatial variations of strain and mechanism amplitude change the cell energy. Through second order in $\eta=l_0/L$, the expansion is
\begin{equation}\label{eq:eta-expansion}
\boldsymbol y
=\boldsymbol y^{[0]}+\eta\boldsymbol y^{[1]}+\eta^2\boldsymbol y^{[2]}+\cdots,
\end{equation}
where the leading state is the conditional equilibrium $\boldsymbol y^{[0]}=\mathbb Y_h\boldsymbol h+\mathbb Z_\theta\theta$ from Eq.~\eqref{eq:reconstruction}. The strain $\boldsymbol h$ and amplitude $\theta$ remain prescribed slow fields. Matching powers of $\eta$ in Eq.~\eqref{eq:T} gives $\boldsymbol y^{[k]}\in\mathcal T$ for $k\geq1$.

The joint field has derivatives $\boldsymbol q_{,j}=(\boldsymbol h_{,j}^{\mathsf T},\theta_{,j})^{\mathsf T}$. Spatial variation enters the member strain through the displacements and rotations at its two ends. Let $\boldsymbol X_{\alpha^\pm}$ be the endpoints of member $\alpha$, $\boldsymbol X_{\alpha/2}=(\boldsymbol X_{\alpha^-}+\boldsymbol X_{\alpha^+})/2$ its midpoint, and $\boldsymbol\Delta_{\alpha^\pm}=\boldsymbol X_{\alpha^\pm}-\boldsymbol X_{\alpha/2}$ the offsets. We express each scalar component $f$ of $\overline{\boldsymbol u}$, $\overline\psi$, $\widehat{\boldsymbol u}_b$, or $\widehat\psi_b$ at the endpoints in terms of its value and derivatives at the midpoint,
\begin{equation}\label{eq:taylor}
f(\boldsymbol X_{\alpha^\pm})
=f(\boldsymbol X_{\alpha/2})
+\nabla f(\boldsymbol X_{\alpha/2})\cdot\boldsymbol\Delta_{\alpha^\pm}
+\frac12\nabla^2f(\boldsymbol X_{\alpha/2}):
(\boldsymbol\Delta_{\alpha^\pm}\otimes\boldsymbol\Delta_{\alpha^\pm})
+\cdots.
\end{equation}
\Needspace{8\baselineskip}
The offsets are $O(l_0)$. The cubic term in the macroscopic displacement contributes to the strain at order $\eta^2$ because the displacement difference is divided by the member length. The resulting member strain is
\begin{equation}\label{eq:s3-strain}
\boldsymbol E_\alpha
=\boldsymbol E_\alpha^{[0]}+\eta\boldsymbol E_\alpha^{[1]}
+\eta^2\boldsymbol E_\alpha^{[2]}+\cdots,
\end{equation}
where the strain coefficients are
\begin{equation}\label{eq:s3-strain-coeff}
\begin{aligned}
\boldsymbol E_\alpha^{[0]}
&=\mathbb L_{h\alpha}^{[0]}\boldsymbol h
 +\mathbb L_{y\alpha}^{[0]}\boldsymbol y^{[0]}
 =\mathbb F_\alpha\boldsymbol q,\\
\boldsymbol E_\alpha^{[1]}
&=\mathbb L_{y\alpha}^{[0]}\boldsymbol y^{[1]}
+\sum_{j=1}^{2}\mathbb G_{\alpha j}\boldsymbol q_{,j},\\
\boldsymbol E_\alpha^{[2]}
&=\mathbb L_{y\alpha}^{[0]}\boldsymbol y^{[2]}
+\sum_{j=1}^{2}\mathbb P_{\alpha j}\boldsymbol y_{,j}^{[1]}
+\sum_{i,j=1}^{2}\mathbb H_{\alpha ij}\boldsymbol q_{,ij},
\end{aligned}
\end{equation}
with $\mathbb L_{i\alpha}^{[0]}=\mathbb L_{i\alpha}$ for $i\in\{h,y\}$ from Eq.~\eqref{eq:leading-member-strain}, and $\mathbb F_\alpha=\bigl(\mathbb L_{h\alpha}^{[0]}+\mathbb L_{y\alpha}^{[0]}\mathbb Y_h,\,\mathbb L_{y\alpha}^{[0]}\mathbb Z_\theta\bigr)$ from Eq.~\eqref{eq:reconstruction}. The $3\times4$ operators $\mathbb F_\alpha$, $\mathbb G_{\alpha j}$ and $\mathbb H_{\alpha ij}$ map $\boldsymbol q$, $\boldsymbol q_{,j}$ and $\boldsymbol q_{,ij}$, respectively, to contributions to the generalized member strain $\boldsymbol E_\alpha$, and the $3\times24$ operator $\mathbb P_{\alpha j}$ maps $\boldsymbol y_{,j}^{[1]}$ to the corresponding strain contribution (explicit expressions in Supplementary Material, Section~\ref{sm:S1.1}).

Substituting Eq.~\eqref{eq:s3-strain} into the cell energy in Eq.~\eqref{eq:4} gives
\begin{equation}\label{eq:s3-W2}
W(\boldsymbol h,\boldsymbol y)
=W^{[0]}(\boldsymbol q)+\eta W^{[1]}(\boldsymbol y^{[1]},\boldsymbol q)
+\eta^2 W^{[2]}(\boldsymbol y^{[1]},\boldsymbol y^{[2]},\boldsymbol q)+\cdots,
\end{equation}
with coefficients
\begin{equation}\label{eq:s3-W-coeff}
\begin{aligned}
&W^{[0]}(\boldsymbol q)
=\frac{1}{2|\Omega_c|}\sum_{\alpha=1}^{24}\int_0^{\ell_\alpha}
(\boldsymbol E_\alpha^{[0]})^{\mathsf T}
\boldsymbol S_\alpha\boldsymbol E_\alpha^{[0]}\,\mathrm ds
=W(\boldsymbol q),\\
&W^{[1]}(\boldsymbol y^{[1]},\boldsymbol q)
=\frac{1}{|\Omega_c|}\sum_{\alpha=1}^{24}\int_0^{\ell_\alpha}
(\boldsymbol E_\alpha^{[0]})^{\mathsf T}
\boldsymbol S_\alpha\boldsymbol E_\alpha^{[1]}\,\mathrm ds,\\
&W^{[2]}(\boldsymbol y^{[1]},\boldsymbol y^{[2]},\boldsymbol q)
=\frac{1}{|\Omega_c|}\sum_{\alpha=1}^{24}\int_0^{\ell_\alpha}
\Big[\frac12(\boldsymbol E_\alpha^{[1]})^{\mathsf T}
\boldsymbol S_\alpha\boldsymbol E_\alpha^{[1]}
+(\boldsymbol E_\alpha^{[0]})^{\mathsf T}
\boldsymbol S_\alpha\boldsymbol E_\alpha^{[2]}\Big]\,\mathrm ds.
\end{aligned}
\end{equation}
Here $W(\boldsymbol q)$ is the conditional cell energy in Eq.~\eqref{eq:Wcoef}. The field arguments in Eq.~\eqref{eq:s3-W-coeff} include the dependence on spatial derivatives given in Eq.~\eqref{eq:s3-strain-coeff}.

\Needspace{6\baselineskip}
We use $[k]$ for the coefficient of $\eta^k$, $\langle k\rangle$ for the contribution including $\eta^k$, and $\langle\leq 2\rangle$ for the sum through second order. Let $\Omega$ be the macroscopic domain of the sheet and $\boldsymbol\nu$ the outward unit normal on $\partial\Omega$. Integrating the cell-averaged energy density over $\Omega$, without discrete summation corrections at the boundary, gives
\begin{equation}\label{eq:s3-macro-energy}
\mathcal E^{\langle \leq 2\rangle}[\boldsymbol y^{[1]},\boldsymbol y^{[2]},\boldsymbol q]
=\int_\Omega\left[
W^{[0]}(\boldsymbol q)+\eta W^{[1]}(\boldsymbol y^{[1]},\boldsymbol q)
+\eta^2 W^{[2]}(\boldsymbol y^{[1]},\boldsymbol y^{[2]},\boldsymbol q)
\right]\mathrm dA.
\end{equation}
For $k=1,2$, the coefficient $W^{[k]}$ contains $\boldsymbol y^{[k]}$ only through
$(\boldsymbol y^{[k]})^{\mathsf T}(\boldsymbol K_{\mathrm{mic}}\boldsymbol y^{[0]}+[\boldsymbol K]^{yh}\boldsymbol h)$,
which vanishes by Eq.~\eqref{eq:cond} because $\boldsymbol y^{[k]}\in\mathcal T$.
Thus $\boldsymbol y^{[2]}$ makes no contribution to Eq.~\eqref{eq:s3-macro-energy}. At prescribed $\boldsymbol q$, only $\boldsymbol y^{[1]}$ remains to be determined, through $W^{[2]}$.

To find the interior equilibrium, we vary $\boldsymbol y^{[1]}$ in Eq.~\eqref{eq:s3-macro-energy} using variations in $\mathcal T$ supported in the interior of $\Omega$. In the uniform lattice, integrating the term in $\delta\boldsymbol y_{,j}^{[1]}$ by parts transfers the derivative to $\boldsymbol q$ and gives
\begin{equation}\label{eq:s3-y1-stationarity}
\delta_{\boldsymbol y^{[1]}}\mathcal E^{\langle \leq 2\rangle}[\boldsymbol y^{[1]},\boldsymbol q]
=\eta^2\int_\Omega(\delta\boldsymbol y^{[1]})^{\mathsf T}
\left[\boldsymbol K_{\mathrm{mic}}\boldsymbol y^{[1]}+\sum_{j=1}^{2}\mathbb D_j\boldsymbol q_{,j}\right]\mathrm dA=0,
\end{equation}
where $\mathbb D_j\in\mathbb R^{24\times4}$ maps $\boldsymbol q_{,j}$ to its contribution to the microscopic driving term,
\begin{equation}\label{eq:s3-D}
\mathbb D_j
=\frac1{|\Omega_c|}\sum_{\alpha=1}^{24}
\int_0^{\ell_\alpha}
\left[
(\mathbb L_{y\alpha}^{[0]})^{\mathsf T}
\boldsymbol{S}_\alpha\mathbb G_{\alpha j}
-\mathbb P_{\alpha j}^{\mathsf T}
\boldsymbol{S}_\alpha\mathbb F_\alpha
\right]\,\mathrm ds,
\qquad j=1,2.
\end{equation}
Since the variations are arbitrary in the interior, the expression in brackets in Eq.~\eqref{eq:s3-y1-stationarity} is orthogonal to $\mathcal T$ pointwise. Applying the constrained inverse $\mathbb V_T$ from Eq.~\eqref{eq:reconstruction} gives
\begin{equation}\label{eq:s3-Y1}
\boldsymbol y^{[1]}=-\mathbb V_T\sum_{j=1}^{2}\mathbb D_j\boldsymbol q_{,j}.
\end{equation}

The remaining first-order coupling between $\boldsymbol E_\alpha^{[0]}$ and the $\boldsymbol q_{,j}$ terms in $\boldsymbol E_\alpha^{[1]}$ gives the energy contribution
\begin{equation}\label{eq:s3-first-order-energy}
\eta\int_\Omega W^{[1]}(\boldsymbol q)\,\mathrm dA
=\int_\Omega\sum_{j=1}^{2}\boldsymbol q^{\mathsf T}\boldsymbol M_j^{(q)}\boldsymbol q_{,j}\,\mathrm dA,
\qquad
\boldsymbol M_j^{(q)}=\frac{\eta}{|\Omega_c|}\sum_{\alpha=1}^{24}
\int_0^{\ell_\alpha}\mathbb F_\alpha^{\mathsf T}\boldsymbol S_\alpha\mathbb G_{\alpha j}\,\mathrm ds.
\end{equation}
The superscript $(q)$ records the joint variables used for the gradient matrices.

At second order, we substitute Eq.~\eqref{eq:s3-Y1} into $W^{[2]}$ and integrate the terms involving $\boldsymbol y_{,j}^{[1]}$ and $\boldsymbol q_{,ij}$ by parts. The energy then splits into a bulk and a boundary contribution,
\begin{equation}\label{eq:s3-second-order-split}
\eta^2\int_\Omega W^{[2]}(\boldsymbol q)\,\mathrm dA
=\eta^2\int_\Omega W_{\mathrm{bulk}}^{[2]}(\boldsymbol q)\,\mathrm dA
+\eta^2\int_{\partial\Omega}W_{\mathrm{bdry}}^{[2]}(\boldsymbol q)\,\mathrm dS,
\end{equation}
where the bulk and boundary densities are
\begin{equation}\label{eq:s3-second-order-densities}
\begin{aligned}
\eta^2 W_{\mathrm{bulk}}^{[2]}(\boldsymbol q)
&=\frac12\sum_{i,j=1}^{2}\boldsymbol q_{,i}^{\mathsf T}
\boldsymbol B_{ij}^{(q)}\boldsymbol q_{,j},\\
\eta^2 W_{\mathrm{bdry}}^{[2]}(\boldsymbol q)
&=\frac{\eta^2}{|\Omega_c|}\sum_{\alpha=1}^{24}\int_0^{\ell_\alpha}
(\mathbb F_\alpha\boldsymbol q)^{\mathsf T}\boldsymbol S_\alpha
\left[
\sum_{j=1}^{2}\nu_j\mathbb P_{\alpha j}\boldsymbol y^{[1]}
+\sum_{i,j=1}^{2}\nu_i\mathbb H_{\alpha ij}\boldsymbol q_{,j}
\right]\,\mathrm ds.
\end{aligned}
\end{equation}

The gradient stiffness coupling $\boldsymbol q_{,i}$ and $\boldsymbol q_{,j}$ is
\begin{equation}\label{eq:s3-Bq}
\boldsymbol B_{ij}^{(q)}
=\eta^2\Bigg\{
\frac1{|\Omega_c|}\sum_{\alpha=1}^{24}
\int_0^{\ell_\alpha}
\Big[
\mathbb G_{\alpha i}^{\mathsf T}
\boldsymbol{S}_\alpha\mathbb G_{\alpha j}
-\mathbb F_\alpha^{\mathsf T}
\boldsymbol{S}_\alpha\mathbb H_{\alpha ij}
-\mathbb H_{\alpha ji}^{\mathsf T}
\boldsymbol{S}_\alpha\mathbb F_\alpha
\Big]\,\mathrm ds
-\mathbb D_i^{\mathsf T}
\mathbb V_T
\mathbb D_j
\Bigg\}.
\end{equation}

\Needspace{9\baselineskip}
For each pair of derivative directions $i,j$, we partition $\boldsymbol B_{ij}^{(q)}$ into strain and amplitude blocks,
\begin{equation}\label{eq:s3-Bblocks}
\boldsymbol B_{ij}^{(q)}
=
\begin{pmatrix}
[\boldsymbol B_{ij}^{(q)}]^{hh} & [\boldsymbol B_{ij}^{(q)}]^{h\theta}\\
\left([\boldsymbol B_{ji}^{(q)}]^{h\theta}\right)^{\mathsf T} & [\boldsymbol B_{ij}^{(q)}]^{\theta\theta}
\end{pmatrix},
\end{equation}
where $[\boldsymbol B_{ij}^{(q)}]^{hh}\in\mathbb R^{3\times3}$ is the strain-gradient stiffness, $[\boldsymbol B_{ij}^{(q)}]^{h\theta}\in\mathbb R^{3\times1}$ is the strain--amplitude gradient coupling, and $[\boldsymbol B_{ij}^{(q)}]^{\theta\theta}$ is the amplitude-gradient coefficient, with units of $[\boldsymbol K_\mathrm{loc}^{(q)}]^{\theta\theta}$ times length squared. Reciprocity of the gradient stiffness, $\boldsymbol B_{ij}^{(q)}=(\boldsymbol B_{ji}^{(q)})^{\mathsf T}$, fixes the lower-left block as $([\boldsymbol B_{ji}^{(q)}]^{h\theta})^{\mathsf T}$ and gives $[\boldsymbol B_{ij}^{(q)}]^{\theta\theta}=[\boldsymbol B_{ji}^{(q)}]^{\theta\theta}$. At fixed macroscopic displacement, $c_n^{\mathrm{fix}}=\sum_{i,j}n_i[\boldsymbol B_{ij}^{(q)}]^{\theta\theta}n_j$.

With the microscopic correction in Eq.~\eqref{eq:s3-Y1}, the relaxed internal energy through second order in $\eta$ depends on the field $\boldsymbol q$. Combining Eqs.~\eqref{eq:s3-macro-energy} and~\eqref{eq:s3-second-order-split} gives
\begin{equation}\label{eq:s3-macro-split}
\mathcal E^{\langle \leq 2\rangle}[\boldsymbol q]
=\underbrace{\int_\Omega
\left[W^{[0]}(\boldsymbol q)+\eta W^{[1]}(\boldsymbol q)
+\eta^2 W_{\mathrm{bulk}}^{[2]}(\boldsymbol q)\right]\mathrm dA}
_{\mathcal E_{\mathrm{bulk}}^{\langle \leq 2\rangle}[\boldsymbol q]}
+\underbrace{\eta^2\int_{\partial\Omega}W_{\mathrm{bdry}}^{[2]}(\boldsymbol q)\,\mathrm dS}
_{\mathcal E_{\mathrm{bdry}}^{\langle 2\rangle}[\boldsymbol q]}.
\end{equation}
Here $\mathcal E_{\mathrm{bdry}}^{\langle 2\rangle}$ retains only the integration-by-parts term from Eq.~\eqref{eq:s3-second-order-split}, whereas passing from the discrete midpoint sum to an area integral also generates termination-dependent Euler--Maclaurin boundary terms \citep[Secs.~3.7 and 4.1]{Ye2024}. Because the interior equations below use variations supported inside $\Omega$, these boundary terms do not affect the bulk equations or attenuation lengths. Effective boundary conditions for a specific cut instead require a separate microscopic boundary-layer analysis \citep{Thbaut2024}.

So far, the cells have relaxed at prescribed $\boldsymbol h$ and $\theta$. A deformable sheet can also redistribute its macroscopic strain to accommodate spatial changes in $\theta$. We use compatible displacement equilibrium to determine how that adjustment changes the restoring and gradient coefficients for attenuation along a given direction.

\subsection{Macroscopic relaxation and attenuation lengths}\label{sec3:attenuation}

An external load conjugate to the mechanism amplitude $\theta$ does work $\mathcal W_{\mathrm{ext}}[\theta]$. With the internal energy in Eq.~\eqref{eq:s3-macro-split}, the total potential is
\begin{equation}\label{eq:s3-potential}
\Pi^{\langle \leq 2\rangle}[\boldsymbol q]
=\mathcal E_{\mathrm{bulk}}^{\langle \leq 2\rangle}[\boldsymbol q]
+\mathcal E_{\mathrm{bdry}}^{\langle 2\rangle}[\boldsymbol q]
-\mathcal W_{\mathrm{ext}}[\theta].
\end{equation}

For plane attenuation, the fields vary along a single direction and are uniform transversely. Let $\boldsymbol n$ be the unit vector along the direction of decay. In the coordinate $\xi=\boldsymbol n\cdot\boldsymbol X$, the compatible kinematics are
\begin{equation}\label{eq:s3-directional-kinematics}
\boldsymbol g=\frac{\mathrm d\overline{\boldsymbol u}}{\mathrm d\xi},
\qquad
\boldsymbol s=\begin{pmatrix}\boldsymbol g\\\theta\end{pmatrix},
\qquad
\boldsymbol q=\mathbb T_n\boldsymbol s,
\qquad
\mathbb T_n
=\begin{pmatrix}
n_1&0&0\\
0&n_2&0\\
n_2/\sqrt2&n_1/\sqrt2&0\\
0&0&1
\end{pmatrix}.
\end{equation}
Using $\boldsymbol q_{,j}=n_j\mathbb T_n\boldsymbol s_{,\xi}$, with $\boldsymbol s_{,\xi}=(\boldsymbol g_{,\xi}^{\mathsf T},\theta_{,\xi})^{\mathsf T}$, gives the directional densities. As in Section~\ref{sec3:spatial}, the field arguments include the spatial derivatives appearing in each density,
\begin{equation}\label{eq:s3-directional-energy}
\begin{alignedat}{2}
&W^{[0]}(\boldsymbol q)=W_n^{[0]}(\boldsymbol s)
=\tfrac12\boldsymbol s^{\mathsf T}\boldsymbol K_n^{(s)}\boldsymbol s,
\qquad &&
\boldsymbol K_n^{(s)}=\mathbb T_n^{\mathsf T}\boldsymbol K_\mathrm{loc}^{(q)}\mathbb T_n,\\
&\eta W^{[1]}(\boldsymbol q)=\eta W_n^{[1]}(\boldsymbol s)
=\boldsymbol s^{\mathsf T}\boldsymbol M_n^{(s)}\boldsymbol s_{,\xi},
\qquad &&
\boldsymbol M_n^{(s)}=\mathbb T_n^{\mathsf T}
\left(\sum_{j=1}^{2}n_j\boldsymbol M_j^{(q)}\right)\mathbb T_n,\\
&\eta^2 W_{\mathrm{bulk}}^{[2]}(\boldsymbol q)=\eta^2 W_n^{[2]}(\boldsymbol s)
=\tfrac12\boldsymbol s_{,\xi}^{\mathsf T}\boldsymbol B_n^{(s)}\boldsymbol s_{,\xi},
\qquad &&
\boldsymbol B_n^{(s)}=\mathbb T_n^{\mathsf T}
\left(\sum_{i,j=1}^{2}n_i n_j\boldsymbol B_{ij}^{(q)}\right)\mathbb T_n.
\end{alignedat}
\end{equation}
For a plane field with transverse periodicity, Eq.~\eqref{eq:s3-potential} gives the potential on the interval $\mathcal{I}$ in $\xi$ per unit transverse length,
\begin{equation}\label{eq:s3-directional-potential}
\Pi_n^{\langle \leq 2\rangle}[\boldsymbol s]
=\int_{\mathcal{I}}\bigl[W_n^{[0]}+\eta W_n^{[1]}+\eta^2 W_n^{[2]}\bigr]\,\mathrm d\xi
+\mathcal E_{n\,\mathrm{bdry}}^{\langle 2\rangle}[\boldsymbol s]
-\mathcal W_{n\,\mathrm{ext}}[\theta].
\end{equation}
At fixed $\theta$, stationarity of Eq.~\eqref{eq:s3-directional-potential} under interior displacement variations gives
\begin{equation}\label{eq:s3-directional-resultant}
\left.\delta\Pi_n^{\langle \leq 2\rangle}[\boldsymbol s]\right|_{\delta\theta=0}=0
\quad\Longrightarrow\quad
\boldsymbol R_{n,\xi}=\boldsymbol0,
\qquad
\boldsymbol R_n=\left[
\boldsymbol K_n^{(s)}\boldsymbol s
+\bigl(\boldsymbol M_n^{(s)}-(\boldsymbol M_n^{(s)})^{\mathsf T}\bigr)\boldsymbol s_{,\xi}
-\boldsymbol B_n^{(s)}\boldsymbol s_{,\xi\xi}
\right]^g,
\end{equation}
where the superscript $g$ selects the force components paired with $\boldsymbol g$ (obtained by integrating $\delta\boldsymbol g=\delta\overline{\boldsymbol u}_{,\xi}$ by parts). On the decaying branch the far-field force increment vanishes, so $\boldsymbol R_n=\boldsymbol0$ throughout $\mathcal{I}$. The finite-strip comparisons impose the same zero resultant by allowing a free macroscopic displacement jump.

At prescribed $\theta(\xi)$, we expand the displacement gradient and the joint state, with $\boldsymbol g^{\langle k\rangle}$ the $k$th-order contribution including its factor of $\eta^k$,
\begin{equation}\label{eq:s3-directional-expansion}
\boldsymbol g=\boldsymbol g^{\langle 0\rangle}+\boldsymbol g^{\langle 1\rangle}+\boldsymbol g^{\langle 2\rangle}+\cdots,
\qquad
\boldsymbol s^{\langle 0\rangle}=\begin{pmatrix}\boldsymbol g^{\langle 0\rangle}\\\theta\end{pmatrix},
\qquad
\boldsymbol s^{\langle 1\rangle}=\begin{pmatrix}\boldsymbol g^{\langle 1\rangle}\\0\end{pmatrix},
\qquad
\boldsymbol s^{\langle 2\rangle}=\begin{pmatrix}\boldsymbol g^{\langle 2\rangle}\\0\end{pmatrix}.
\end{equation}
Since $\boldsymbol M_n^{(s)}$ and $\boldsymbol B_n^{(s)}$ already include $\eta$ and $\eta^2$, respectively, the first-order balance uses the first-gradient term on $\boldsymbol s^{\langle 0\rangle}_{,\xi}$. Substituting Eq.~\eqref{eq:s3-directional-expansion} into Eq.~\eqref{eq:s3-directional-resultant}, with $[\boldsymbol K_n^{(s)}]^{gg}$ positive definite, gives the first two balances and their solutions,
\begin{equation}\label{eq:s3-g-corrections}
\begin{alignedat}{2}
&\boldsymbol R_n^{\langle 0\rangle}=[\boldsymbol K_n^{(s)}]^{gg}\boldsymbol g^{\langle 0\rangle}+[\boldsymbol K_n^{(s)}]^{g\theta}\theta=\boldsymbol0,
\qquad &&\boldsymbol g^{\langle 0\rangle}=-([\boldsymbol K_n^{(s)}]^{gg})^{-1}[\boldsymbol K_n^{(s)}]^{g\theta}\theta,\\
&\boldsymbol R_n^{\langle 1\rangle}=[\boldsymbol K_n^{(s)}]^{gg}\boldsymbol g^{\langle 1\rangle}+\boldsymbol d_n\theta_{,\xi}=\boldsymbol0,
\qquad &&\boldsymbol g^{\langle 1\rangle}=-([\boldsymbol K_n^{(s)}]^{gg})^{-1}\boldsymbol d_n\theta_{,\xi},
\end{alignedat}
\end{equation}
where $\boldsymbol d_n=[(\boldsymbol M_n^{(s)}-(\boldsymbol M_n^{(s)})^{\mathsf T})\boldsymbol r_n]^g$. The vector $\boldsymbol r_n=\bigl(-([\boldsymbol K_n^{(s)}]^{gg})^{-1}[\boldsymbol K_n^{(s)}]^{g\theta},\,1\bigr)^{\mathsf T}$ is the zeroth-order state at unit amplitude, so $\boldsymbol s^{\langle 0\rangle}=\boldsymbol r_n\theta$. The second-order force balance gives $\boldsymbol g^{\langle 2\rangle}\propto\theta_{,\xi\xi}$, whose contribution through the stationary local energy vanishes.

Let $\boldsymbol s[\theta]$ be the state obtained from displacement equilibrium at prescribed $\theta$. Substituting this state into Eq.~\eqref{eq:s3-directional-potential} gives the relaxed potential
\begin{equation}\label{eq:s3-relaxed-potential}
\Pi_n^{\langle \leq 2\rangle}[\theta]
=\Pi_n^{\langle \leq 2\rangle}[\boldsymbol s[\theta]]
=\frac12\int_{\mathcal{I}}\bigl(k_n\theta^2+c_n\theta_{,\xi}^2\bigr)\,\mathrm d\xi
+\mathcal E_{n\,\mathrm{bdry}}^{\langle \leq 2\rangle}[\theta]
-\mathcal W_{n\,\mathrm{ext}}[\theta],
\end{equation}
where
\begin{equation}\label{eq:s3-cn}
\begin{aligned}
k_n&=[\boldsymbol K_n^{(s)}]^{\theta\theta}-([\boldsymbol K_n^{(s)}]^{g\theta})^{\mathsf T}
([\boldsymbol K_n^{(s)}]^{gg})^{-1}[\boldsymbol K_n^{(s)}]^{g\theta},\\
c_n&=\boldsymbol r_n^{\mathsf T}\boldsymbol B_n^{(s)}\boldsymbol r_n
-\boldsymbol d_n^{\mathsf T}([\boldsymbol K_n^{(s)}]^{gg})^{-1}\boldsymbol d_n.
\end{aligned}
\end{equation}
The local term $\tfrac12 k_n\theta^2$ gives the restoring energy density of a locally uniform amplitude. The subtraction in $k_n$ accounts for the reduction due to the compatible zeroth-order displacement. The gradient term $\tfrac12 c_n\theta_{,\xi}^2$ measures the cost of varying the amplitude along $\boldsymbol n$. The first term in $c_n$ gives the gradient cost along the zeroth-order state, and the subtraction accounts for the first-order displacement relaxation. The first-order term in Eq.~\eqref{eq:s3-directional-potential} reduces to a total derivative in $\theta^2$ and is absorbed into the endpoint energy $\mathcal E_{n\,\mathrm{bdry}}^{\langle \leq 2\rangle}[\theta]$ in Eq.~\eqref{eq:s3-relaxed-potential}.

We vary $\theta$ in the interior of a source-free interval, so the boundary energy and the external work have zero variation. Integrating the gradient term in Eq.~\eqref{eq:s3-relaxed-potential} by parts gives the amplitude balance
\begin{equation}\label{eq:s3-euler}
-c_n\frac{\mathrm d^2\theta}{\mathrm d\xi^2}
+k_n\theta=0.
\end{equation}
In a half-space $\xi\geq0$ with $k_n,c_n>0$, the bulk solution with effective endpoint amplitude $\theta(0)=\theta_0$ and $\theta\to0$ as $\xi\to\infty$ is
\begin{equation}\label{eq:40}
\theta(\xi)=\theta_0e^{-\xi/\ell_\theta(\boldsymbol n)},
\qquad
\ell_\theta(\boldsymbol n)
=\sqrt{\frac{c_n}{k_n}}.
\end{equation}
The length $\ell_\theta(\boldsymbol n)$ is the distance along $\boldsymbol n$ over which the bulk amplitude falls to $1/e$ of its effective endpoint value. Increasing $k_n$ shortens this distance, and increasing $c_n$ lengthens it. When the macroscopic displacement perturbation is instead suppressed ($\boldsymbol g=\boldsymbol 0$), Eq.~\eqref{eq:s3-cn} reduces to the fixed-displacement coefficients $[\boldsymbol K_\mathrm{loc}^{(q)}]^{\theta\theta}$ and $c_n^{\mathrm{fix}}$, giving $\ell_\theta^{\mathrm{fix}}(\boldsymbol n)=\sqrt{c_n^{\mathrm{fix}}/[\boldsymbol K_\mathrm{loc}^{(q)}]^{\theta\theta}}$. Equation~\eqref{eq:40} applies to source-free, transversely uniform plane attenuation in a uniform periodic lattice with $k_n,c_n>0$; predicting finite-source or boundary-driven fields further requires specifying the loading and boundary conditions.

\FloatBarrier
\section{Validation and control of mechanism fields}\label{sec4}

We now use the continuum model to examine how beam elasticity, cell geometry, and boundary loading govern mechanism fields, and compare the predictions against finite element (FE) simulations of the discrete beam network. Throughout this section, we perform independent FE simulations in Abaqus using Timoshenko beam elements (B21), with numerical details given in Supplementary Material, Section~\ref{sm:S2.1}.

\subsection{Effect of beam elasticity on attenuation}\label{sec:elasticity}

To isolate beam elasticity, we first consider the fully extended Square cell ($r=1$, $\phi=45^\circ$). Small panel rotations then induce no first-order macroscopic strain, so the mechanism decouples from macroscopic deformation. By $90^\circ$ symmetry, $k_n$ and $c_n$ reduce to isotropic constants $k_\theta$ and $c_\theta$. From Eqs.~\eqref{eq:Wcoef} and~\eqref{eq:s3-Bq},
\begin{equation}\label{eq:square-closed}
\frac{k_\theta}{EA/l_0}=2\beta\chi(\rho),
\qquad
\frac{c_\theta}{EA\,l_0}=\frac14-\beta\mathcal A(\rho),
\qquad
\frac{\ell_\theta}{\sqrt{A_c}}
=\frac{1}{8}\sqrt{\frac{1-4\beta\mathcal A(\rho)}{\beta\chi(\rho)}},
\end{equation}
where $A_c=|\Omega_c|$ ($\sqrt{A_c}=a=2\sqrt2\,l_0$), $\beta=EI/(EA\,l_0^2)$ is the bending-to-axial stiffness ratio, $\rho=\kappa_sGA\,l_0^2/(EI)$ is the shear-to-bending stiffness ratio, and the shear-dependent factors are
\[
\chi(\rho)=\frac{12\rho}{\rho+12}+\frac{3\sqrt2\,\rho}{\rho+6},
\qquad
\mathcal A(\rho)=\frac{3\rho}{2}\left(\frac{2}{\rho+12}+\frac{\sqrt2}{\rho+6}\right)
\frac{\chi(\rho)+2+\sqrt2}{\dfrac{6\rho}{\rho+12}+2+\sqrt2}.
\]
Both $\chi(\rho)$ and $\mathcal A(\rho)$ are positive and increase monotonically with $\rho$. Because the beam stiffnesses $(EA,EI,\kappa_sGA)$ enter Eq.~\eqref{eq:square-closed} only through $\beta$ and $\rho$, scaling Young's modulus $E$ uniformly at fixed Poisson ratio and cross section does not change the attenuation length. Changing the decay length therefore requires varying $\beta$ or $\rho$. Although a homogeneous isotropic beam links the two ratios through $\beta\rho=\kappa_s/[2(1+\nu)]$, we vary $\beta$ and $\rho$ independently below to separate bending and shear effects.

\begin{figure}[!htbp]
\centering
\includegraphics[width=\linewidth]{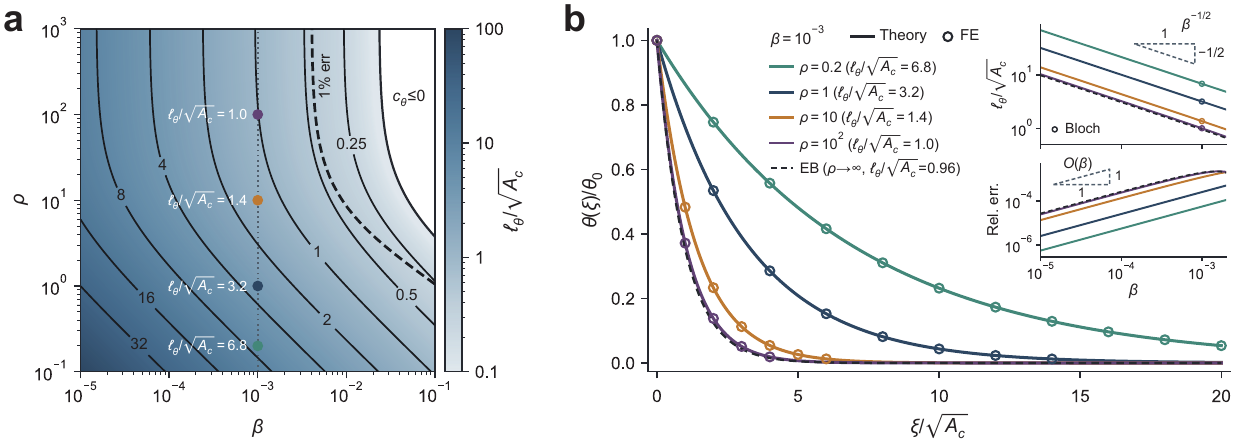}
\caption{Uniform beam elasticity in the Square cell ($r=1$, $\phi=45^\circ$, $\sqrt{A_c}=a=2\sqrt{2}\,l_0$).
(a) Attenuation length map over $(\beta,\rho)$ with the discrete-error and second-order breakdown boundaries.
(b) Plane decay profiles from Eq.~\eqref{eq:square-closed} and FE compared with the Euler--Bernoulli (EB) limit, with insets showing scaling and error against discrete Bloch roots.}
\label{fig:elasticity}
\end{figure}

According to Eq.~\eqref{eq:square-closed}, we plot the attenuation length over the $(\beta,\rho)$ plane in Fig.~\ref{fig:elasticity}a and compare the predicted decay profiles against discrete FE simulations in Fig.~\ref{fig:elasticity}b. As shown in Fig.~\ref{fig:elasticity}a, the attenuation length decreases monotonically with increasing $\beta$ at fixed $\rho$. As $\beta$ increases further, the continuum prediction first crosses the dashed $1\%$ discrete-error boundary and then enters the white $c_\theta\le0$ region bounded by $\beta=1/[4\mathcal A(\rho)]$. In the $c_\theta\le0$ region, the second-order truncation breaks down, although the discrete network itself remains stable. By contrast, lowering $\rho$ at fixed $\beta$ increases $\ell_\theta$ and pushes both boundaries to larger $\beta$, so the continuum model stays valid over a wider range of $\beta$.

In Fig.~\ref{fig:elasticity}b, the decay length rises monotonically above the dashed Euler--Bernoulli limit ($\rho\to\infty$, $\ell_\theta=0.96\sqrt{A_c}$) as $\rho$ decreases. As shown in the insets of Fig.~\ref{fig:elasticity}b, $\ell_\theta$ scales as $\beta^{-1/2}$ and the relative error against discrete Bloch roots scales as $O(\beta)$ at small $\beta$ (Supplementary Material, Section~\ref{sm:S1.2}). These trends can be seen directly from Eq.~\eqref{eq:square-closed}. Raising $\beta$ increases the local restoring stiffness $k_\theta$ and reduces the gradient stiffness $c_\theta$, whereas lowering $\rho$ reduces both $\chi(\rho)$ and $\mathcal A(\rho)$, which softens $k_\theta$ and raises $c_\theta$. At fixed $\rho$ and small $\beta$, we have $c_\theta\approx\tfrac14EA\,l_0$ and $k_\theta\propto\beta$, which recovers $\ell_\theta\propto\beta^{-1/2}$.

\begin{figure}[!htbp]
\centering
\includegraphics[width=\linewidth]{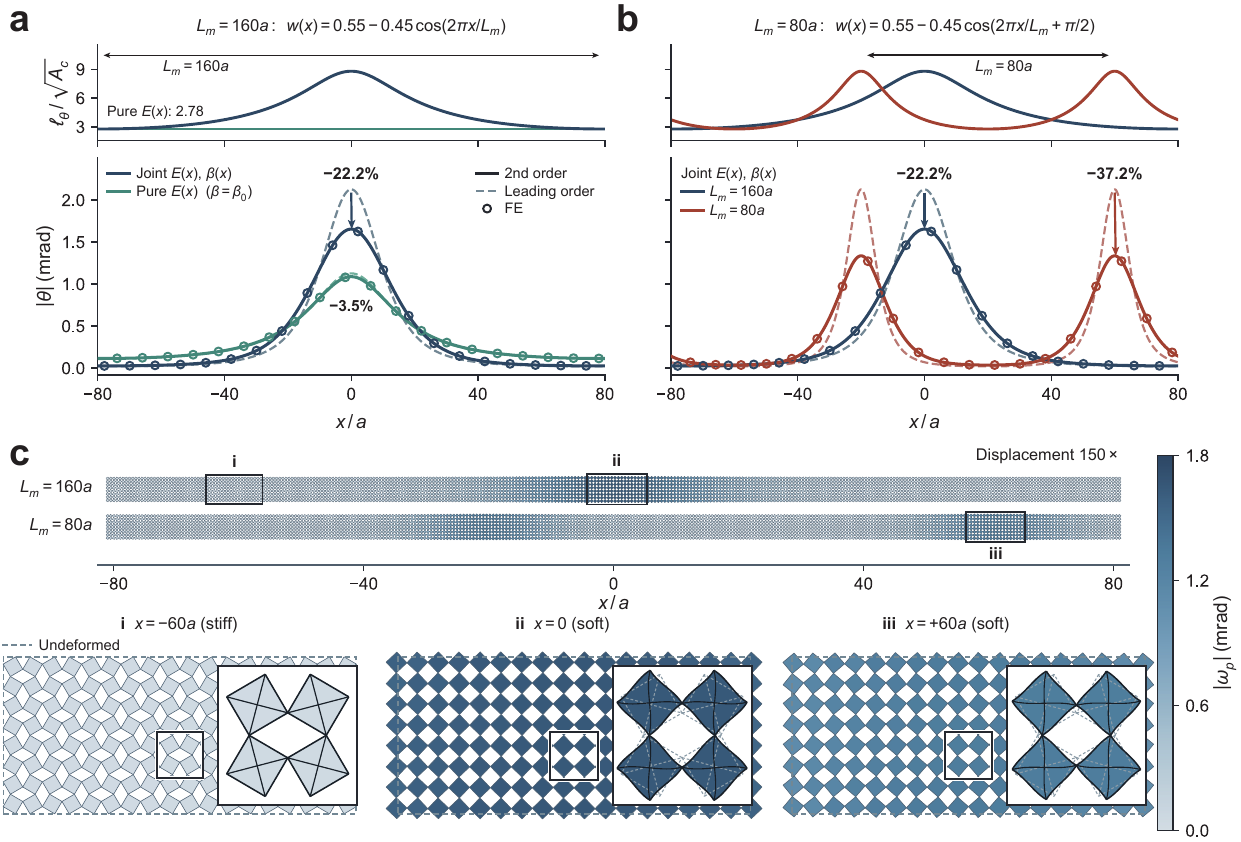}
\caption{Spatially graded elasticity in a square-panel strip ($r=1$, $\phi=60^\circ$, $a=2l_0(\cos\phi+\sin\phi)$, $\bar\varepsilon_{11}=10^{-4}$).
(a) Pure-$E$ versus joint $E,\beta$ grading at $L_m=160a$.
(b) Period comparison under joint grading.
(c) Deformed FE strips under joint grading with enlarged regions and single-cell insets.}
\label{fig:graded}
\end{figure}

Beyond uniform beam elasticity, we further consider kirigami structures with macroscopically graded properties. Here we study a square-panel strip ($r=1$, $\phi=60^\circ$) of length $L=160a$ with free lateral edges under uniaxial average strain $\bar\varepsilon_{11}=10^{-4}$ (Fig.~\ref{fig:graded}). We solve this strip using the graded continuum model in the Supplementary Material (Section~\ref{sm:S1.2}). We compare pure-$E$ grading, where $E(x)=E_0 w(x)$ and $\beta(x)=\beta_0$, against joint $E,\beta$ grading, where $E(x)=E_0 w(x)$ and $\beta(x)=\beta_0 w(x)$, using $\beta_0=10^{-4}$, $\nu=0.3$, $\kappa_s=5/6$, and
\begin{equation}\label{eq:grading-profiles}
w(x)=0.55-0.45\cos\!\left(\frac{2\pi x}{L_m}+\varphi_0\right),
\end{equation}
where $L_m$ is the modulation period, $\varphi_0$ is a phase shift, and $w(x)\in[0.1,1]$.

At $L_m=160a$ (Fig.~\ref{fig:graded}a), pure-$E$ grading keeps the local attenuation length uniform and produces only weak gradient smoothing relative to the leading-order response. By contrast, under joint $E,\beta$ grading, reducing $\beta(x)$ in the central zone increases the local attenuation length and strongly lowers and broadens the rotation peak. Halving the modulation period to $L_m=80a$ doubles $\ell_\theta/L_m$ and reduces the peak further (Fig.~\ref{fig:graded}b). Across all cases, the discrete FE profiles closely match the second-order continuum predictions, whereas the leading-order model misses the nonlocal peak reduction.

In Fig.~\ref{fig:graded}c, we further show the deformed FE strips and single-cell insets under joint $E,\beta$ grading. The soft zones (\textbf{ii}, \textbf{iii}) develop larger panel rotations and greater lateral expansion than the stiff zone (\textbf{i}), while the single-cell insets show localized hinge flexure. We conclude that grading the stiffness ratio $\beta(x)$, rather than Young's modulus $E(x)$ alone, changes the local attenuation length and lowers the rotation peaks.
\FloatBarrier

\Needspace{6\baselineskip}
\subsection{Directional attenuation across cell geometries}\label{sec:geometry}

\begin{figure}[!htbp]
\centering
\includegraphics[width=\linewidth]{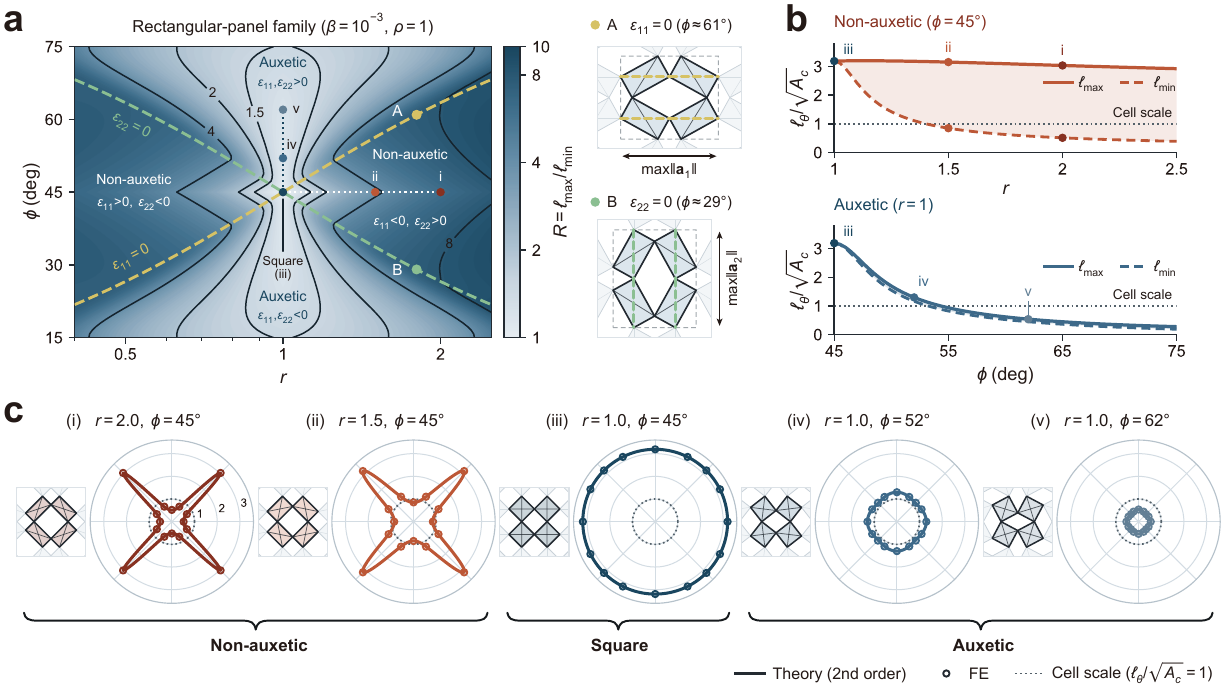}
\caption{Directional attenuation in rectangular-panel cells ($\boldsymbol p_b=\boldsymbol0$, $\beta=10^{-3}$, $\rho=1$).
(a) Anisotropy map over $(r,\phi)$ with zero-strain lines and locking schematics at $r=1.8$.
(b) Orthogonal slices through the Square cell (iii).
(c) Polar attenuation profiles at points (i)--(v) from theory and FE strips under local rotational excitation.}
\label{fig:rect-anisotropy}
\end{figure}

According to Eqs.~\eqref{eq:s3-cn} and~\eqref{eq:40}, cell geometry controls directional attenuation through compatible macroscopic relaxation in $k_n$ and neighbor gradient coupling in $c_n$. To quantify directional contrast across geometries, we define the anisotropy ratio $\mathcal R=\ell_{\max}/\ell_{\min}$, where $\ell_{\max}$ and $\ell_{\min}$ are the maximum and minimum attenuation lengths over all directions. In this subsection, we examine both the rectangular-panel family ($\boldsymbol p_b=\boldsymbol0$) and general quadrilateral cells with periodic hinge offsets ($\boldsymbol p_b\neq\boldsymbol0$).

For the rectangular-panel family, we plot $\mathcal R$ over $(r,\phi)$ in Fig.~\ref{fig:rect-anisotropy}a and show representative slices and polar profiles in Figs.~\ref{fig:rect-anisotropy}b,c. As shown in Fig.~\ref{fig:rect-anisotropy}a, the macroscopic strain induced by uniform panel rotation vanishes along $\varepsilon_{11}=0$ ($\phi=\arctan r$) and $\varepsilon_{22}=0$ ($\phi=\arctan(1/r)$), where the panel diagonals lock $\|\boldsymbol a_1\|$ or $\|\boldsymbol a_2\|$ at a maximum. These two lines cross at the fully extended Square cell ($r=1$, $\phi=45^\circ$) and divide $(r,\phi)$ into auxetic (same-sign) and non-auxetic (opposite-sign) quadrants.

In the non-auxetic quadrants, uniform panel rotation stretches one axis and contracts the other. Along two directions with zero transverse strain, $k_n$ stays on the soft bending scale $O(\beta EA/l_0)$, whereas the other directions stiffen axially. Moving along the non-auxetic slice at $\phi=45^\circ$ therefore keeps $\ell_{\max}$ nearly flat while suppressing $\ell_{\min}$ below the cell scale $\sqrt{A_c}$ (Fig.~\ref{fig:rect-anisotropy}b). In Fig.~\ref{fig:rect-anisotropy}c, this contrast pinches the circular Square profile (iii) into a sharp four-lobed star in cells (ii) and (i). Strong anisotropy thus comes from stiffening the hard axes rather than extending the soft ones.

In the auxetic quadrants, however, uniform panel rotation stretches or contracts both axes together, so no direction has zero transverse strain. Moving along the auxetic slice at $r=1$ therefore stiffens all directions axially. The polar curve shrinks to just above $\sqrt{A_c}$ in cell (iv) and below $\sqrt{A_c}$ in cell (v), while $\mathcal R$ stays close to unity (Figs.~\ref{fig:rect-anisotropy}b,c). In Fig.~\ref{fig:rect-anisotropy}c, the second-order continuum curves agree closely with the FE strip attenuation lengths across all five cells.

\begin{figure}[!htbp]
\centering
\includegraphics[width=\linewidth]{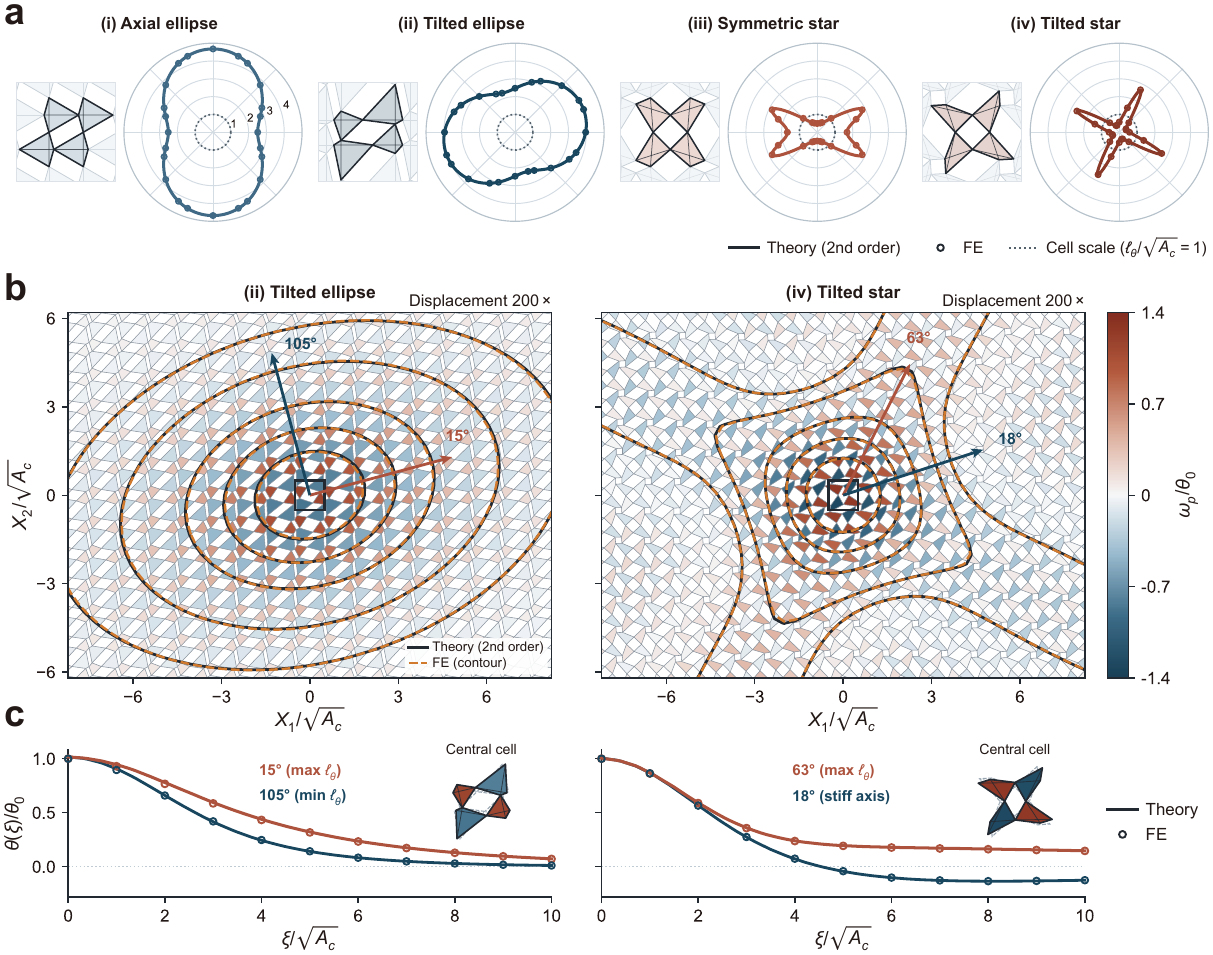}
\caption{Directional control via periodic hinge offsets ($\boldsymbol p_b\neq\boldsymbol0$) on the Square lattice ($\beta=10^{-3}$, $\rho=1$).
(a) Four representative cells with polar attenuation profiles from theory and FE strip simulations.
(b) Two-dimensional $65\times65$ periodic responses of cells (ii) and (iv) under a localized excitation on the central cell, with theory and FE contours at $0.10,0.20,0.40,0.60$, and $0.80$ (normalized by the central-cell amplitude $\theta_0$).
(c) Radial decay of $\theta(\xi)/\theta_0$ along the marked rays with deformed central-cell insets.}
\label{fig:general-anisotropy}
\end{figure}

Beyond rectangular cells, we observe a similar coupling rule in general quadrilateral cells with periodic hinge offsets ($\boldsymbol p_b\neq\boldsymbol0$), although they lack simple quadrant boundaries. Adding these offsets on the Square lattice also allows us to rotate the principal axes away from the lattice directions (Fig.~\ref{fig:general-anisotropy}a; hinge offsets are listed in Supplementary Material, Table~\ref{tab:S.offsets}). When the offset keeps the mechanism decoupled from macroscopic strain, directional attenuation is governed mainly by $c_n$. Orthotropic offsets lengthen $\ell_\theta$ along one lattice axis in the Axial ellipse (i, $\mathcal R=1.87$), whereas breaking mirror symmetry tilts the elliptic axes without shearing the lattice in the Tilted ellipse (ii, $\mathcal R=1.76$). When the offset instead activates macroscopic strain coupling, compatible relaxation in $k_n$ creates sharp four-lobed channels in the Symmetric star (iii, $\mathcal R=5.84$). Breaking mirror symmetry then rotates these star channels to arbitrary angles in the Tilted star (iv, $\mathcal R=6.91$).

In Figs.~\ref{fig:general-anisotropy}b,c, we further examine how these directional attenuation lengths govern two-dimensional fields on $65\times65$ periodic sheets. We apply a localized central excitation at zero average strain, implemented as a mechanism force with narrow Gaussian weights across the central cells (Supplementary Material, Section~\ref{sm:S2.1}), and normalize the response by the central-cell amplitude $\theta_0$. In the Tilted ellipse sheet (ii), the deformed panels and amplitude contours form a smooth ellipse, and the radial profiles decay monotonically along the $15^\circ$ and $105^\circ$ principal axes. In the Tilted star sheet (iv), strain coupling directs the response into rotated X-shaped beams, with slow decay along the $63^\circ$ axis and a negative dip along the stiff $18^\circ$ axis. Extending this geometric rule from periodic to nonperiodic kirigami layouts~\citep{Celli2018,Choi2019}, we show how to design branching and curved rotation paths (Supplementary Material, Section~\ref{sm:S2.2} and Fig.~\ref{fig:S.paths}).

\subsection{Boundary control of interior fields}\label{sec:boundary}

In practical kirigami actuators and sensors, deformation is often driven from the edges rather than from interior sources. Here, we use the Square cell and the Tilted ellipse cell from Fig.~\ref{fig:general-anisotropy}a(ii) to show how prescribed boundary rotations control the interior field. Because panel rotation is decoupled from macroscopic strain in both cells, we adopt a scalar approximation with $\boldsymbol h=\boldsymbol0$. Specifically, we consider a transversely periodic strip $\Omega=[0,L_x]\times[-L_y/2,L_y/2]$ of length $L_x$ along $X_1$ and period $L_y$ along $X_2$, driven by prescribed end profiles $\theta(0,X_2)=\theta_L(X_2)$ and $\theta(L_x,X_2)=\theta_R(X_2)$. For an unloaded interior, stationarity of Eq.~\eqref{eq:s3-potential} gives the scalar bulk equation
\begin{equation}\label{eq:s43-pde}
-c_{11}\theta_{,11}-2c_{12}\theta_{,12}-c_{22}\theta_{,22}+k\theta=0,
\end{equation}
where $c_{ij}=[\boldsymbol B_{ij}^{(q)}]^{\theta\theta}$ forms the symmetric positive-definite gradient stiffness matrix $\boldsymbol c$ and $k=[\boldsymbol K_\mathrm{loc}^{(q)}]^{\theta\theta}$ is the local restoring stiffness.

Expanding $\theta(X_1,X_2)=\sum_{j=-\infty}^{\infty}\hat\theta_j(X_1)e^{\mathrm i\zeta_jX_2}$ along the periodic direction $X_2$ with transverse wavenumber $\zeta_j=2\pi j/L_y$ decouples Eq.~\eqref{eq:s43-pde} mode by mode. Each interior Fourier coefficient is a linear superposition of the left- and right-end inputs $\hat\theta_{L,j}$ and $\hat\theta_{R,j}$,
\begin{equation}\label{eq:s43-mode}
\hat\theta_j(X_1)=H_{L,j}(X_1)\,\hat\theta_{L,j}+H_{R,j}(X_1)\,\hat\theta_{R,j},
\qquad
\mu_j=\frac{\sqrt{(c_{11}c_{22}-c_{12}^2)\zeta_j^2+c_{11}k}}{c_{11}},
\end{equation}
where $H_{L,j}(X_1)$ and $H_{R,j}(X_1)$ are the end-to-interior transfer functions and $\mu_j$ is the axial decay rate along $X_1$. Two physical effects follow directly from Eq.~\eqref{eq:s43-mode}. Because $\boldsymbol c$ is positive definite ($c_{11}c_{22}-c_{12}^2>0$), finer transverse features with larger $|\zeta_j|$ increase $\mu_j$ and decay faster into the strip. Meanwhile, a nonzero off-diagonal stiffness $c_{12}$ adds an axial phase shift that translates any transverse profile along $X_2$ with slope $c_{12}/c_{11}$. In a long Square strip ($c_{12}=0$), evaluating the scalar bulk energy shows that symmetric dual-end driving requires roughly half the energy of single-end driving for the same midplane amplitude.

\begin{figure}[!htbp]
\centering
\includegraphics[width=\linewidth]{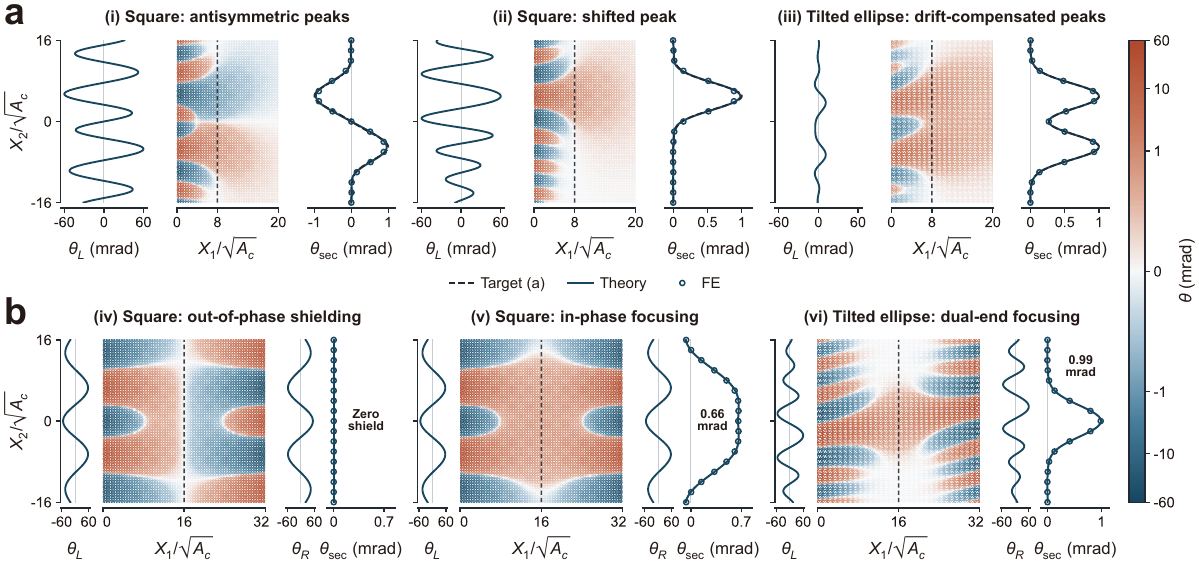}
\caption{Boundary control in $32\sqrt{A_c}\times64\sqrt{A_c}$ periodic strips ($\beta=10^{-4}$, $\rho=1$) built from the Square cell and the Fig.~\ref{fig:general-anisotropy}a(ii) Tilted ellipse cell.
(a) Single-end actuation ($\theta_R=0$) targeting $X_1=8\sqrt{A_c}$.
(b) Dual-end actuation targeting the midplane $X_1=16\sqrt{A_c}$.
Each panel shows the end inputs, deformed lattice field on a symmetric logarithmic color scale, and target-section profile.}
\label{fig:boundary-control}
\end{figure}

To find end profiles $\theta_L$ and $\theta_R$ matching a target interior section without amplifying rapidly decaying high-frequency modes, we invert Eq.~\eqref{eq:s43-mode} using constrained least squares. Explicit expressions for the transfer functions and bulk energy, together with the constrained inversion settings, are given in Supplementary Material, Section~\ref{sm:S2.3}. We apply this framework to single-end actuation in Fig.~\ref{fig:boundary-control}a and dual-end actuation in Fig.~\ref{fig:boundary-control}b on the Square strip ($c_{12}=0$) and the Tilted ellipse strip ($c_{12}\neq0$). In the five target-matching cases, $\theta_L$ and $\theta_R$ obey a common bulk-energy budget and an end-amplitude bound of $60\ \mathrm{mrad}$. The shielding case simply reverses $\theta_R$ from the in-phase focusing profile. To verify these predictions, we also run discrete FE simulations on a $32\times64$ periodic strip with prescribed mechanism displacements at the cut end hinges.

As shown in Fig.~\ref{fig:boundary-control}a, single-end actuation ($\theta_R=0$) targets the interior section $X_1=8\sqrt{A_c}$ in cases~(i)--(iii). In the Square strip, modes propagate straight along $X_1$, so the left-end input reproduces both antisymmetric peaks in Fig.~\ref{fig:boundary-control}a(i) and a shifted peak in Fig.~\ref{fig:boundary-control}a(ii). In the Tilted ellipse strip, the nonzero $c_{12}$ causes the interior field to drift upward along $X_2$. Shifting the left input downward compensates for this oblique drift and delivers symmetric centered peaks at $X_1=8\sqrt{A_c}$ (Fig.~\ref{fig:boundary-control}a(iii)).

In Fig.~\ref{fig:boundary-control}b, we turn to dual-end actuation targeting the midplane $X_1=16\sqrt{A_c}$ in cases~(iv)--(vi). In the Square strip, opposite end inputs ($\theta_R=-\theta_L$) cancel identically at the midplane and shield the interior (Fig.~\ref{fig:boundary-control}b(iv)). Equal end inputs ($\theta_R=\theta_L$) instead reinforce across the central region to focus panel rotation (Fig.~\ref{fig:boundary-control}b(v)). Producing the same midplane amplitude then requires half the end amplitude and roughly half the bulk elastic energy of single-end driving. In the Tilted ellipse strip, offsetting the left and right inputs in opposite directions steers the two oblique beams to meet at the midplane center (Fig.~\ref{fig:boundary-control}b(vi)). Across all six cases in Figs.~\ref{fig:boundary-control}a,b, the discrete FE section profiles closely match the analytical continuum predictions of Eqs.~\eqref{eq:s43-pde} and~\eqref{eq:s43-mode}.
\FloatBarrier

\section{Conclusions}\label{sec5}

We have developed a second-order asymptotic homogenization framework to predict the directional decay of soft rotational modes in quadrilateral kirigami from unit-cell geometry and beam elasticity. By retaining the panel rotation amplitude as an independent field, the theory determines the directional restoring stiffness $k_n$ and gradient stiffness $c_n$ directly from the unit-cell elastic energy. The resulting attenuation length $\ell_\theta(\boldsymbol{n}) = \sqrt{c_n/k_n}$ is directional because both $c_n$ and $k_n$ depend on the propagation direction $\boldsymbol{n}$ and on compatible macroscopic deformation. For the square cell, we find that member stiffness ratios set the baseline decay length, and varying the bending-to-axial stiffness ratio tunes local attenuation in graded strips. In rectangular and general quadrilateral cells, neighbor coupling produces only mild elliptic anisotropy when panel rotation decouples from macroscopic strain. In contrast, when strain coupling is active, compatible macroscopic relaxation strongly softens two preferred directions and creates sharp star-shaped anisotropy. Finally, for finite strips driven at their ends, the reduced continuum model shows how boundary patterns are spatially filtered and how end loading can shape, steer, shield, or focus the interior field.

However, the present framework has several limitations that also point to possible extensions. The continuum model is accurate when the decay length is much larger than the unit cell. Near cut edges or along stiff directions where decay occurs within a few cells, discrete beam calculations are still needed to capture the local response. Using a single rotation amplitude further assumes that the rotational mode stays much softer than the other internal modes of the cell. Because the analysis is linear, it applies to small deformations, such as the onset of deployment or small-amplitude actuation and sensing. Larger panel rotations will change the cell geometry nonlinearly. Future work may extend this framework to finite rotations and lattices with multiple soft modes, along with experimental validation on physical kirigami sheets.

\section*{CRediT authorship contribution statement}
\textbf{Xuwei Sun:} Methodology, Software, Validation, Investigation, Visualization, Writing -- original draft.
\textbf{Yangkun Du:} Conceptualization, Methodology, Supervision, Writing -- review \& editing, Funding acquisition.
\textbf{Yang Ye:} Conceptualization, Methodology, Formal analysis, Writing -- review \& editing.
\textbf{Jian Li:} Investigation, Writing -- review \& editing.
\textbf{Lizichen Chen:} Investigation, Writing -- review \& editing.
\textbf{Yafei Wang:} Investigation, Writing -- review \& editing.
\textbf{Weiqiu Chen:} Conceptualization, Supervision, Writing -- review \& editing, Funding acquisition.

\section*{Declaration of competing interest}
The authors declare that they have no known competing financial interests or personal relationships that could have appeared to influence the work reported in this paper.

\section*{Data availability}
Supporting derivations, numerical details, and nonperiodic layout benchmarks are provided in the Supplementary Material. Additional data will be made available on request.

\section*{Acknowledgements}
This work was supported by the National Natural Science Foundation of China (Grant Nos. 12602263, W2511009, 125B2042, and 12672131). The work was also partially supported by the specialized research projects of Huanjiang Laboratory, Zhuji, Zhejiang Province, China, and the 111 Project, China (No. B21034).

\FloatBarrier
\medskip
\setlength{\bibsep}{0pt plus 0.2pt}

\clearpage
\setcounter{section}{0}
\setcounter{subsection}{0}
\setcounter{equation}{0}
\setcounter{figure}{0}
\setcounter{table}{0}
\setcounter{topnumber}{3}
\setcounter{totalnumber}{3}
\renewcommand{\topfraction}{0.95}
\renewcommand{\textfraction}{0.05}
\renewcommand{\floatpagefraction}{0.92}
\makeatletter
\setlength{\@fptop}{0pt}
\makeatother
\renewcommand{\thesection}{S\arabic{section}}
\renewcommand{\thesubsection}{\thesection.\arabic{subsection}}
\renewcommand{\theequation}{S\arabic{equation}}
\renewcommand{\thefigure}{S\arabic{figure}}
\renewcommand{\thetable}{S\arabic{table}}
\renewcommand{\theHsection}{S\arabic{section}}
\renewcommand{\theHsubsection}{S\arabic{section}.\arabic{subsection}}
\renewcommand{\theHequation}{S\arabic{equation}}
\renewcommand{\theHfigure}{S\arabic{figure}}
\renewcommand{\theHtable}{S\arabic{table}}
\renewcommand{\headeright}{Supplementary Material}

\phantomsection\addcontentsline{toc}{section}{Supplementary Material}
\begingroup
\centering
\hrule height 2pt
\vskip 0.15in
{\Large\scshape Supplementary Material\par}
{\normalsize\itshape Directional attenuation of mechanism fields in quadrilateral kirigami\par}
\vskip 0.2in
\hrule height 2pt
\endgroup

\section{Supporting theoretical derivations}\label{sm:S1}

\subsection{Unit-cell kinematics and gradient operators}\label{sm:S1.1}

Here we give the explicit Timoshenko member-strain maps used in Eqs.~\eqref{eq:member-constitutive}--\eqref{eq:13}. Let member $\alpha$ run from node $\boldsymbol X_{\alpha^-}$ to $\boldsymbol X_{\alpha^+}$, belonging to Bravais node classes $b^-, b^+\in\{1,\ldots,8\}$, with member vector $\boldsymbol\ell_\alpha=\boldsymbol X_{\alpha^+}-\boldsymbol X_{\alpha^-}$ and length $\ell_\alpha$. From the local end displacements and rotations, we collect the axial elongation, transverse shear--bending offset, and rotation difference into the endpoint deformation vector
\begin{equation}\label{eq:S.endpoint-vec}
\boldsymbol\delta_\alpha
=\bigl(u_{\alpha^+}-u_{\alpha^-},\;
v_{\alpha^+}-v_{\alpha^-}-\tfrac12\ell_\alpha(\psi_{\alpha^-}+\psi_{\alpha^+}),\;
\psi_{\alpha^+}-\psi_{\alpha^-}\bigr)^{\mathsf T}.
\end{equation}
Under static equilibrium of an unloaded Timoshenko beam, the section strain in Eq.~\eqref{eq:member-constitutive} is linear in this vector, $\boldsymbol E_\alpha(s)=\mathbb A_\alpha(s)\boldsymbol\delta_\alpha$. The $3\times3$ matrix $\mathbb A_\alpha(s)$ and the $3\times24$ endpoint maps $\mathbb U_{\alpha^\pm}$ acting on $\boldsymbol y$ in Eq.~\eqref{eq:hy} are
\begin{equation}\label{eq:S.section-strain}
\mathbb A_\alpha(s)=
\begin{pmatrix}
\ell_\alpha^{-1}&0&0\\
0&\dfrac{12(\ell_\alpha/2-s)}{\ell_\alpha^3(1+\Phi_\alpha)}&\ell_\alpha^{-1}\\
0&\dfrac{\Phi_\alpha}{\ell_\alpha(1+\Phi_\alpha)}&0
\end{pmatrix},
\qquad
\mathbb U_{\alpha^\pm}\boldsymbol y=
\begin{pmatrix}
\pm l_0\,\boldsymbol e_\alpha^{\mathrm{ax}}\cdot\widehat{\boldsymbol u}_{b^\pm}\\
\pm l_0\,\boldsymbol e_\alpha^{\mathrm{tr}}\cdot\widehat{\boldsymbol u}_{b^\pm}-\tfrac12\ell_\alpha\widehat\psi_{b^\pm}\\
\pm\widehat\psi_{b^\pm}
\end{pmatrix}.
\end{equation}
Combining the affine macroscopic displacement jump $\boldsymbol\varepsilon\boldsymbol\ell_\alpha$ with the microscopic fluctuation gives the strain maps in Eq.~\eqref{eq:leading-member-strain},
\begin{equation}\label{eq:S.endpoint-maps}
\mathbb L_{h\alpha}(s)\boldsymbol h=
\mathbb A_\alpha(s)\begin{pmatrix}
\boldsymbol e_\alpha^{\mathrm{ax}}\cdot\boldsymbol\varepsilon\boldsymbol\ell_\alpha\\
\boldsymbol e_\alpha^{\mathrm{tr}}\cdot\boldsymbol\varepsilon\boldsymbol\ell_\alpha\\0
\end{pmatrix},
\qquad
\mathbb L_{y\alpha}(s)=\mathbb A_\alpha(s)\bigl(\mathbb U_{\alpha^-}+\mathbb U_{\alpha^+}\bigr).
\end{equation}
Integrating $\mathbb A_\alpha(s)$ against $\boldsymbol S_\alpha$ evaluates the beam integrals in Eq.~\eqref{eq:13} analytically,
\begin{equation}\label{eq:S.member-stiff}
\int_0^{\ell_\alpha}\mathbb A_\alpha(s)^{\mathsf T}\boldsymbol S_\alpha\mathbb A_\alpha(s)\,\mathrm ds
=\operatorname{diag}\!\left(\frac{EA}{\ell_\alpha},\,\frac{12EI}{\ell_\alpha^3(1+\Phi_\alpha)},\,\frac{EI}{\ell_\alpha}\right).
\end{equation}

For a panel with corner displacements $\boldsymbol u_{\gamma m}$ and reference offsets $\boldsymbol r_{\gamma m}$ from the panel centroid ($m=1,\ldots,4$), the least-squares rigid panel rotation used in Eq.~\eqref{eq:mnorm} and finite element postprocessing is
\begin{equation}\label{eq:S.panel-rot}
\omega_\gamma
=\frac{\sum_{m=1}^{4}\bigl((\boldsymbol r_{\gamma m})_1(\boldsymbol u_{\gamma m})_2-(\boldsymbol r_{\gamma m})_2(\boldsymbol u_{\gamma m})_1\bigr)}
{\sum_{m=1}^{4}\|\boldsymbol r_{\gamma m}\|^2}.
\end{equation}

To write the gradient operators in Eq.~\eqref{eq:s3-strain-coeff}, we group the leading response of Eq.~\eqref{eq:reconstruction} into the $24\times4$ matrix $\mathbb Y=(\mathbb Y_h,\mathbb Z_\theta)$, so that $\boldsymbol y^{[0]}=\mathbb Y\boldsymbol q$. Let $(\boldsymbol\ell_\alpha)_j$ be the Cartesian components of $\boldsymbol\ell_\alpha$, and define the directional derivative along member $\alpha$ as $\partial_\alpha=\boldsymbol\ell_\alpha\cdot\nabla$. Substituting the midpoint expansion Eq.~\eqref{eq:taylor} into Eq.~\eqref{eq:S.endpoint-vec} and using strain compatibility from Eq.~\eqref{eq:macro-strain-rotation} gives the operators in Eq.~\eqref{eq:s3-strain-coeff}, with $\eta$ and $\eta^2$ absorbed to match Eqs.~\eqref{eq:s3-first-order-energy} and~\eqref{eq:s3-Bq},
\begin{equation}\label{eq:S.gradient-maps}
\begin{aligned}
\eta\mathbb P_{\alpha j}&=\tfrac12(\boldsymbol\ell_\alpha)_j\,\mathbb A_\alpha(s)\bigl(\mathbb U_{\alpha^+}-\mathbb U_{\alpha^-}\bigr),\\
\eta\sum_{j=1}^{2}\mathbb G_{\alpha j}\boldsymbol q_{,j}
&=\mathbb A_\alpha(s)\!\left[
\begin{pmatrix}0\\0\\\partial_\alpha\overline\psi\end{pmatrix}
+\tfrac12\bigl(\mathbb U_{\alpha^+}-\mathbb U_{\alpha^-}\bigr)\mathbb Y\partial_\alpha\boldsymbol q
\right],\\
\eta^2\sum_{i,j=1}^{2}\mathbb H_{\alpha ij}\boldsymbol q_{,ij}
&=\mathbb A_\alpha(s)\!\left[
\begin{pmatrix}
\tfrac1{24}\boldsymbol e_\alpha^{\mathrm{ax}}\cdot\partial_\alpha^3\overline{\boldsymbol u}\\
\tfrac1{24}\boldsymbol e_\alpha^{\mathrm{tr}}\cdot\partial_\alpha^3\overline{\boldsymbol u}-\tfrac18\ell_\alpha\partial_\alpha^2\overline\psi\\
0
\end{pmatrix}
+\tfrac18\bigl(\mathbb U_{\alpha^-}+\mathbb U_{\alpha^+}\bigr)\mathbb Y\partial_\alpha^2\boldsymbol q\right].
\end{aligned}
\end{equation}

\subsection{Discrete Bloch attenuation length and spatially graded continuum}\label{sm:S1.2}

For the discrete Bloch reference in Fig.~\ref{fig:elasticity}, consider a plane Bloch wave along unit direction $\boldsymbol n$ with wave vector $\boldsymbol\zeta=\zeta\boldsymbol n$. Applying the midpoint-to-endpoint phase factors to $\mathbb U_{\alpha^\pm}$ gives the Bloch strain map and microscopic Bloch stiffness,
\begin{equation}\label{eq:S.Bloch-assembly}
\begin{aligned}
\mathbb L_\alpha(\zeta,s)&=\mathbb A_\alpha(s)\bigl(
e^{-\mathrm i\zeta\boldsymbol n\cdot\boldsymbol\ell_\alpha/2}\mathbb U_{\alpha^-}
+e^{\mathrm i\zeta\boldsymbol n\cdot\boldsymbol\ell_\alpha/2}\mathbb U_{\alpha^+}\bigr),\\
\boldsymbol K_{\mathrm{mic}}(\boldsymbol\zeta)
&=\frac1{|\Omega_c|}\sum_{\alpha=1}^{24}\int_0^{\ell_\alpha}
\mathbb L_\alpha(-\zeta,s)^{\mathsf T}\boldsymbol S_\alpha\mathbb L_\alpha(\zeta,s)\,\mathrm ds.
\end{aligned}
\end{equation}
Condensing the complementary subspace $\mathcal T$ leaves a $3\times3$ stiffness $\boldsymbol K_n(\zeta)$ on the mean translation and mechanism amplitude. Eliminating the mean translation by the Schur complement gives the soft-branch dispersion relation and discrete attenuation length ($\operatorname{Im}\zeta>0$),
\begin{equation}\label{eq:S.root}
[\boldsymbol K_n(\zeta)]^{\theta\theta}
-[\boldsymbol K_n(\zeta)]^{\theta u}\bigl([\boldsymbol K_n(\zeta)]^{uu}\bigr)^{-1}
[\boldsymbol K_n(\zeta)]^{u\theta}=0,
\qquad
\ell_\theta^{\mathrm{disc}}=\frac{1}{\operatorname{Im}\zeta}.
\end{equation}
For the Square cell at fixed $\rho>0$, expanding the left-hand side of Eq.~\eqref{eq:S.root} at small $\zeta$ gives $k_n+c_n\zeta^2+O(\zeta^4)$. Because $|\zeta l_0|^2=O(\beta)$ on the soft branch, the relative difference between Eq.~\eqref{eq:square-closed} and $\ell_\theta^{\mathrm{disc}}$ scales as $O(\beta)$ as $\beta\to0^+$ (inset of Fig.~\ref{fig:elasticity}b).

For the graded strips in Fig.~\ref{fig:graded}, the member stiffnesses $\boldsymbol S_\alpha(x)$ and local response $\mathbb Y(x)$ vary smoothly along $x=X_1$. Expanding the cell response along $x$ adds a zeroth-derivative matrix $\mathbb D_{\mathrm{gr}}(x)$ to Eq.~\eqref{eq:s3-Y1}, so that the first-order correction becomes $\eta\boldsymbol y^{[1]}=-\mathbb V_T(\mathbb D_{\mathrm{gr}}\boldsymbol q+\eta\mathbb D_1\boldsymbol q_{,x})$ with
\begin{equation}\label{eq:S.graded-energy}
\mathbb D_{\mathrm{gr}}(x)
=\frac1{|\Omega_c|}\sum_{\alpha=1}^{24}\left[
\int_0^{\ell_\alpha}(\mathbb L_{y\alpha}^{[0]})^{\mathsf T}\boldsymbol S_\alpha(\eta\mathbb P_{\alpha 1}\mathbb Y_{,x})\,\mathrm ds
-\partial_x\int_0^{\ell_\alpha}(\eta\mathbb P_{\alpha 1})^{\mathsf T}\boldsymbol S_\alpha\mathbb F_\alpha\,\mathrm ds\right].
\end{equation}
Here all local operators and stiffnesses are evaluated at $x$, and $\partial_x$ differentiates the entire integral. Eliminating $\eta\boldsymbol y^{[1]}$ gives the one-dimensional graded bulk energy per unit width
\begin{equation}\label{eq:S.graded-density}
\mathcal E_{\mathrm{bulk}}^{\langle\le2\rangle}[\boldsymbol q]
=\int_0^L\!\left(
\frac12\boldsymbol q^{\mathsf T}\boldsymbol K_{\mathrm{gr}}^{(q)}\boldsymbol q
+\boldsymbol q^{\mathsf T}\boldsymbol M_{\mathrm{gr}}^{(q)}\boldsymbol q_{,x}
+\frac12\boldsymbol q_{,x}^{\mathsf T}\boldsymbol B_{11}^{(q)}\boldsymbol q_{,x}
\right)\mathrm dx,
\end{equation}
where $\boldsymbol B_{11}^{(q)}(x)$ is evaluated from Eq.~\eqref{eq:s3-Bq} and the graded local and first-gradient stiffnesses are
\begin{align}
\boldsymbol K_{\mathrm{gr}}^{(q)}
&=\boldsymbol K_{\mathrm{loc}}^{(q)}
+\frac1{|\Omega_c|}\sum_{\alpha=1}^{24}\int_0^{\ell_\alpha}\Bigl[
2\operatorname{sym}\!\bigl(\mathbb F_\alpha^{\mathsf T}\boldsymbol S_\alpha(\eta\mathbb P_{\alpha 1}\mathbb Y_{,x}+\tfrac18(\boldsymbol\ell_\alpha)_1^2\mathbb L_{y\alpha}^{[0]}\mathbb Y_{,xx})\bigr)\nonumber\\
&\quad+(\eta\mathbb P_{\alpha 1}\mathbb Y_{,x})^{\mathsf T}\boldsymbol S_\alpha(\eta\mathbb P_{\alpha 1}\mathbb Y_{,x})\Bigr]\mathrm ds
-\mathbb D_{\mathrm{gr}}^{\mathsf T}\mathbb V_T\mathbb D_{\mathrm{gr}},\label{eq:S.graded-K}\\
\boldsymbol M_{\mathrm{gr}}^{(q)}
&=\boldsymbol M_1^{(q)}
+\frac1{|\Omega_c|}\sum_{\alpha=1}^{24}\left[\int_0^{\ell_\alpha}\Bigl(
(\eta\mathbb P_{\alpha 1}\mathbb Y_{,x})^{\mathsf T}\boldsymbol S_\alpha(\eta\mathbb G_{\alpha 1})
+\tfrac14(\boldsymbol\ell_\alpha)_1^2\mathbb F_\alpha^{\mathsf T}\boldsymbol S_\alpha\mathbb L_{y\alpha}^{[0]}\mathbb Y_{,x}\Bigr)\mathrm ds\right.\nonumber\\
&\quad\left.-\partial_x\int_0^{\ell_\alpha}\mathbb F_\alpha^{\mathsf T}\boldsymbol S_\alpha(\eta^2\mathbb H_{\alpha 11})\,\mathrm ds\right]
-\mathbb D_{\mathrm{gr}}^{\mathsf T}\mathbb V_T(\eta\mathbb D_1),\label{eq:S.graded-M}
\end{align}
with $\operatorname{sym}\boldsymbol A=(\boldsymbol A+\boldsymbol A^{\mathsf T})/2$. Because the lateral edges in Fig.~\ref{fig:graded} are free, the local attenuation length is evaluated under plane stress by relaxing all three components of $\boldsymbol h$.

\section{Numerical examples and simulation settings}\label{sm:S2}

\subsection{Finite element settings and two-dimensional continuum solver}\label{sm:S2.1}

All finite element simulations are run in Abaqus with reference axial stiffness $EA=10^6\ \mathrm N$ and reference length $l_0=1\ \mathrm{mm}$, as summarized in Table~\ref{tab:S.fe}. Linear Timoshenko beam elements (\texttt{B21}) are used throughout, except for cubic Euler--Bernoulli elements (\texttt{B23}) in the $\rho\to\infty$ limit of Fig.~\ref{fig:elasticity}b and quadratic Timoshenko elements (\texttt{B22}) for the ZJU path in Fig.~\ref{fig:S.paths}b.

\begin{table}[!htbp]
\centering
\caption{Summary of Abaqus finite element models ($EA=10^6\ \mathrm N$, $l_0=1\ \mathrm{mm}$).}
\label{tab:S.fe}
\small
\renewcommand{\arraystretch}{1.15}
\setlength{\tabcolsep}{4pt}
\begin{tabular}{@{}llll@{}}
\toprule
Benchmark & Domain & Mesh / member & Boundary conditions and loading \\
\midrule
Fig.~\ref{fig:elasticity}b & Uniform Square strips & 16 \texttt{B21} (8 \texttt{B23}, $\rho\to\infty$) & Transverse periodicity, zero resultant \\
Fig.~\ref{fig:graded} & $160\times4$ graded strip & 16 \texttt{B21} & Periodic in $x$, free lateral edges, $\bar\varepsilon_{11}=10^{-4}$ \\
Figs.~\ref{fig:rect-anisotropy}c, \ref{fig:general-anisotropy}a & 25 / 38 rational strips & 8 \texttt{B21} & Transverse periodicity, interior decay fit \\
Figs.~\ref{fig:general-anisotropy}b,c & $65\times65$ periodic sheet & 4 \texttt{B21} & Zero average strain, central Gaussian force ($\sigma=1.5\sqrt{A_c}$) \\
Fig.~\ref{fig:S.paths}a & $41\times41$ periodic lattice & 4 \texttt{B21} & Snowflake pattern, local load at A \\
Fig.~\ref{fig:S.paths}b & $55\times31$ periodic lattice & 4 \texttt{B22} & ZJU path pattern, local load at A \\
Fig.~\ref{fig:boundary-control} & $32\times64$ cut strip & 4 \texttt{B21} & Transverse periodicity, end displacements $\theta_L\boldsymbol m,\ \theta_R\boldsymbol m$ \\
\bottomrule
\end{tabular}
\end{table}

For the $65\times65$ sheets in Figs.~\ref{fig:general-anisotropy}b,c, the central Gaussian load is scaled to give central-cell amplitude $\theta_0$, and the continuum contours are solved from Eq.~\eqref{eq:s3-macro-split} on the same periodic grid using a two-dimensional Fourier transform. Since the load and cell amplitudes are defined at each cell origin, we multiply each node $b$ in $\mathbb L_\alpha(\zeta,s)$ of Eq.~\eqref{eq:S.Bloch-assembly} by $e^{-\mathrm i\boldsymbol\zeta\cdot\boldsymbol x_b}$ to shift its phase from $\boldsymbol x_b$ to that origin.

In addition, Table~\ref{tab:S.offsets} lists the Square reference node positions $\boldsymbol x_b^0/a$ ($a=2\sqrt2\,l_0$, node numbering as in Fig.~\ref{fig:geometry}b) and periodic hinge offsets $\boldsymbol p_b/a$ defining the four general quadrilateral cells in Fig.~\ref{fig:general-anisotropy}a, where cell~(ii) is also used in Fig.~\ref{fig:boundary-control}.

\begin{table}[!htbp]
\centering
\caption{Normalized Square reference positions $\boldsymbol x_b^0/a$ and periodic hinge offsets $\boldsymbol p_b/a$ ($a=2\sqrt2\,l_0$) for the four general quadrilateral cells in Fig.~\ref{fig:general-anisotropy}a.}
\label{tab:S.offsets}
\footnotesize
\renewcommand{\arraystretch}{1.12}
\setlength{\tabcolsep}{4.5pt}
\begin{tabular}{@{}cccccc@{}}
\toprule
$b$ & $\boldsymbol x_b^0/a$ & (i) Axial ellipse & (ii) Tilted ellipse & (iii) Symmetric star & (iv) Tilted star \\
\midrule
1 & $(0.25,\,0.00)$ & $(0,\,0)$ & $(-0.1361,\,-0.1903)$ & $(-0.0400,\,0)$ & $(-0.1375,\,-0.0999)$ \\
2 & $(0.00,\,0.75)$ & $(+0.1800,\,0)$ & $(+0.0108,\,-0.0669)$ & $(0,\,+0.1600)$ & $(-0.0999,\,+0.1375)$ \\
3 & $(0.25,\,0.50)$ & $(0,\,0)$ & $(-0.1361,\,-0.1166)$ & $(0,\,0)$ & $(0,\,0)$ \\
4 & $(0.00,\,0.25)$ & $(-0.1800,\,0)$ & $(+0.0091,\,+0.0673)$ & $(0,\,-0.1600)$ & $(+0.0999,\,-0.1375)$ \\
5 & $(0.75,\,0.00)$ & $(0,\,0)$ & $(+0.1522,\,+0.1964)$ & $(+0.0400,\,0)$ & $(+0.1375,\,+0.0999)$ \\
6 & $(0.50,\,0.75)$ & $(+0.1800,\,0)$ & $(-0.0721,\,-0.0669)$ & $(0,\,0)$ & $(0,\,0)$ \\
7 & $(0.75,\,0.50)$ & $(0,\,0)$ & $(+0.1522,\,+0.1221)$ & $(0,\,0)$ & $(0,\,0)$ \\
8 & $(0.50,\,0.25)$ & $(-0.1800,\,0)$ & $(+0.0743,\,+0.0673)$ & $(0,\,0)$ & $(0,\,0)$ \\
\bottomrule
\end{tabular}
\end{table}

\subsection{Nonperiodic hinge-guided patterns}\label{sm:S2.2}

\begin{figure}[!htbp]
\centering
\includegraphics[width=\linewidth]{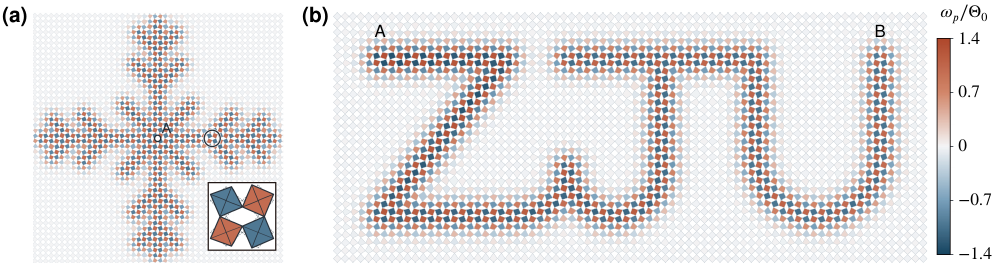}
\caption{Panel rotations normalized by the reference amplitude $\Theta_0$ at A ($\beta=10^{-6}$, $\rho=1$). Displacements are magnified $400\times$. (a) Snowflake with the circled cell enlarged. (b) ZJU path from A to B.}
\label{fig:S.paths}
\end{figure}

For the nonperiodic patterns in Fig.~\ref{fig:S.paths}, we keep the panel centers $\boldsymbol c_p$ fixed on the Square lattice and prescribe opposite target rotations of magnitudes $\omega_p^0,\omega_{p'}^0>0$ on neighboring panels~\citep{Celli2018,Choi2019}. Matching velocities at the shared hinge places it at
\begin{equation}\label{eq:S.hinge}
\boldsymbol x_{pp'}=\frac{\omega_p^0\boldsymbol c_p+\omega_{p'}^0\boldsymbol c_{p'}}{\omega_p^0+\omega_{p'}^0}.
\end{equation}
Along each target path, $\omega_p^0$ follows a smooth Gaussian profile above a small background value. Using the Abaqus models in Table~\ref{tab:S.fe}, a local load at A sets the reference amplitude $\Theta_0$ via Eqs.~\eqref{eq:mnorm} and~\eqref{eq:S.panel-rot}.

At $\beta=10^{-6}$ and $\rho=1$, the parent Square attenuation length from Eq.~\eqref{eq:square-closed} is $\ell_\theta\simeq101a$, which is longer than both the snowflake arm ($10.5a$) and the ZJU path ($81.5a$), so the amplitude at B reaches $80\%$ of that at A. Increasing $\beta$ to $10^{-5}$ shortens $\ell_\theta$ to $32a$ and lowers transmission at B to $21\%$.
\FloatBarrier

\subsection{Boundary-control transfer functions and inversion}\label{sm:S2.3}

Solving Eq.~\eqref{eq:s43-pde} mode by mode with prescribed end amplitudes $\hat\theta_{L,j}$ and $\hat\theta_{R,j}$ gives Eq.~\eqref{eq:s43-mode} with transfer functions
\begin{equation}\label{eq:S.transfer}
H_{L,j}(X_1)=e^{-\mathrm i(c_{12}/c_{11})\zeta_j X_1}\frac{\sinh[\mu_j(L_x-X_1)]}{\sinh(\mu_j L_x)},
\qquad
H_{R,j}(X_1)=e^{\mathrm i(c_{12}/c_{11})\zeta_j(L_x-X_1)}\frac{\sinh(\mu_j X_1)}{\sinh(\mu_j L_x)}.
\end{equation}
Substituting Eqs.~\eqref{eq:s43-mode} and~\eqref{eq:S.transfer} into the scalar bulk energy and integrating by parts gives
\begin{equation}\label{eq:S.bulk-energy}
\begin{aligned}
\mathcal E_{\mathrm{bulk}}[\theta]
&=\frac12\int_\Omega\bigl(k\theta^2+\nabla\theta^{\mathsf T}\boldsymbol c\,\nabla\theta\bigr)\,\mathrm dA\\
&=\frac{L_y}{2}\sum_{j=-\infty}^{\infty}c_{11}\mu_j\left[
\coth(\mu_j L_x)\bigl(|\hat\theta_{L,j}|^2+|\hat\theta_{R,j}|^2\bigr)
-\frac{2}{\sinh(\mu_j L_x)}\operatorname{Re}\!\left(
e^{-\mathrm i(c_{12}/c_{11})\zeta_j L_x}\,\hat\theta_{R,j}^*\,\hat\theta_{L,j}
\right)\right],
\end{aligned}
\end{equation}
where $(\cdot)^*$ denotes complex conjugation.

\begin{figure}[!htbp]
\centering
\includegraphics[width=\linewidth]{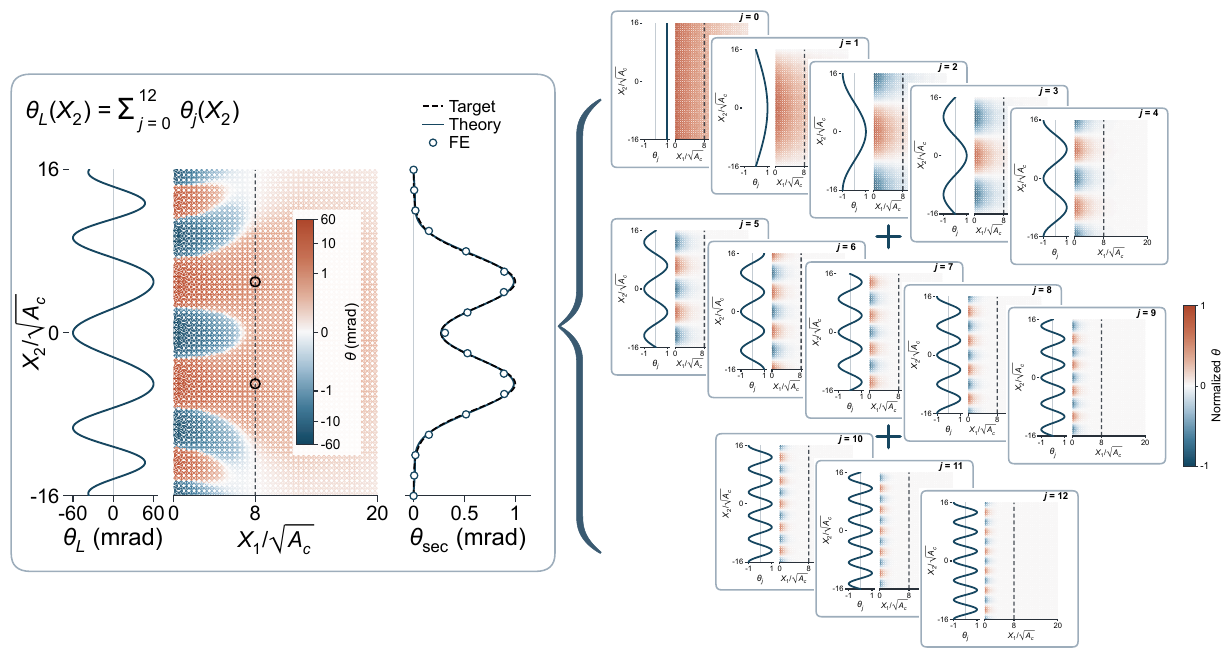}
\caption{Fourier mode decomposition of the single-end Square boundary-control problem ($\beta=10^{-4}$, $\rho=1$, target section $X_1=8\sqrt{A_c}$). The left panel shows the summed boundary input, deformed lattice field, and target-section profile, while the right panels show the individual harmonics $j=0,\ldots,12$, whose axial decay becomes faster with mode order $j$.}
\label{fig:S.fourier}
\end{figure}

To match a target profile $\theta_{\mathrm{tar}}(X_2)$ at section $X_1=d$ while limiting rapidly decaying high-order modes, we keep the first 13 transverse harmonics ($|j|\le12$) and solve the least-squares problem
\begin{equation}\label{eq:S.constrained-ls}
\begin{aligned}
\min_{\hat\theta_{L,j},\,\hat\theta_{R,j}} \quad &
\sum_{m=1}^{64}\bigl|\theta(d,X_{2,m})-\theta_{\mathrm{tar}}(X_{2,m})\bigr|^2,\\
\text{subject to} \quad &
\mathcal E_{\mathrm{bulk}}[\theta]\le 5.775\ \mathrm J,
\qquad
|\theta_L(X_2)|,\,|\theta_R(X_2)|\le 60\ \mathrm{mrad},
\end{aligned}
\end{equation}
where $X_{2,m}$ are the 64 transverse cell-row positions and single-end cases set $\theta_R=0$. Figure~\ref{fig:S.fourier} shows this mode decomposition for a single-end Square strip targeting two equal peaks at $X_1=8\sqrt{A_c}$. Higher-order modes decay faster along $X_1$ as $j$ increases, and summing the first 13 modes ($j=0,\ldots,12$) matches the target profile in both theory and Abaqus FE. Table~\ref{tab:S.targets} lists the target sections, Gaussian target profiles (peak amplitude $1\ \mathrm{mrad}$), and end conditions for all six cases in Fig.~\ref{fig:boundary-control}, where the Tilted ellipse strip has drift slope $c_{12}/c_{11}=0.18$. For Abaqus verification, we cut a $32\times64$ periodic strip along inter-cell hinge columns and apply the mechanism displacements $\theta_L(X_2)\boldsymbol m$ and $\theta_R(X_2)\boldsymbol m$ at the cut ends (Table~\ref{tab:S.fe}).

\begin{table}[!htbp]
\centering
\caption{Boundary-control cases and target Gaussian profiles in Fig.~\ref{fig:boundary-control} (peak amplitude $1\ \mathrm{mrad}$).}
\label{tab:S.targets}
\small
\renewcommand{\arraystretch}{1.15}
\setlength{\tabcolsep}{5pt}
\begin{tabular}{@{}lllll@{}}
\toprule
Case & Cell & Section $d$ & End condition & Target profile $\theta_{\mathrm{tar}}(X_2)$ \\
\midrule
(i) & Square & $8\sqrt{A_c}$ & $\theta_R=0$ & Opposite peaks at $X_2=\pm5\sqrt{A_c}$, width $2.5\sqrt{A_c}$ \\
(ii) & Square & $8\sqrt{A_c}$ & $\theta_R=0$ & Single peak at $X_2=+5\sqrt{A_c}$, width $2.5\sqrt{A_c}$ \\
(iii) & Tilted ellipse & $8\sqrt{A_c}$ & $\theta_R=0$ & Equal peaks at $X_2=\pm5\sqrt{A_c}$, width $2.5\sqrt{A_c}$ \\
(iv) & Square & $16\sqrt{A_c}$ & $\theta_R=-\theta_L$ & Zero midplane (reversed right input of case (v)) \\
(v) & Square & $16\sqrt{A_c}$ & $\theta_R=\theta_L$ & Equal peaks at $X_2=\pm5\sqrt{A_c}$, width $2.5\sqrt{A_c}$ \\
(vi) & Tilted ellipse & $16\sqrt{A_c}$ & Dual-end & Centered peak at $X_2=0$, width $3.0\sqrt{A_c}$ \\
\bottomrule
\end{tabular}
\end{table}
\FloatBarrier


\begin{thebibliography}{21}
\expandafter\ifx\csname natexlab\endcsname\relax\def\natexlab#1{#1}\fi
\providecommand{\url}[1]{\texttt{#1}}
\providecommand{\href}[2]{#2}
\providecommand{\path}[1]{#1}
\providecommand{\DOIprefix}{doi:}
\providecommand{\ArXivprefix}{arXiv:}
\providecommand{\URLprefix}{URL: }
\providecommand{\Pubmedprefix}{pmid:}
\providecommand{\doi}[1]{\href{http://dx.doi.org/#1}{\path{#1}}}
\providecommand{\Pubmed}[1]{\href{pmid:#1}{\path{#1}}}
\providecommand{\bibinfo}[2]{#2}
\ifx\xfnm\relax \def\xfnm[#1]{\unskip,\space#1}\fi
\bibitem[{Audoly and Lestringant(2023)}]{Audoly2023}
\bibinfo{author}{Audoly, B.}, \bibinfo{author}{Lestringant, C.},
 \bibinfo{year}{2023}.
\newblock \bibinfo{title}{An energy approach to asymptotic, higher-order,
 linear homogenization}.
\newblock \bibinfo{journal}{Journal of Theoretical, Computational and Applied
 Mechanics}, \bibinfo{pages}{11414}.
\bibitem[{Audoly et~al.(2026)Audoly, Lestringant and Nassar}]{Audoly2026}
\bibinfo{author}{Audoly, B.}, \bibinfo{author}{Lestringant, C.},
 \bibinfo{author}{Nassar, H.}, \bibinfo{year}{2026}.
\newblock \bibinfo{title}{Homogenizing elastic lattices with mechanisms}.
\newblock \bibinfo{journal}{European Journal of Mechanics - A/Solids}
 \bibinfo{volume}{117}, \bibinfo{pages}{105956}.
\bibitem[{Celli et~al.(2018)Celli, McMahan, Ramirez, Bauhofer, Naify, Hofmann,
 Audoly and Daraio}]{Celli2018}
\bibinfo{author}{Celli, P.}, \bibinfo{author}{McMahan, C.},
 \bibinfo{author}{Ramirez, B.}, \bibinfo{author}{Bauhofer, A.},
 \bibinfo{author}{Naify, C.}, \bibinfo{author}{Hofmann, D.},
 \bibinfo{author}{Audoly, B.}, \bibinfo{author}{Daraio, C.},
 \bibinfo{year}{2018}.
\newblock \bibinfo{title}{Shape-morphing architected sheets with non-periodic
 cut patterns}.
\newblock \bibinfo{journal}{Soft Matter} \bibinfo{volume}{14},
 \bibinfo{pages}{9744--9749}.
\bibitem[{Choi et~al.(2019)Choi, Dudte and Mahadevan}]{Choi2019}
\bibinfo{author}{Choi, G.P.T.}, \bibinfo{author}{Dudte, L.H.},
 \bibinfo{author}{Mahadevan, L.}, \bibinfo{year}{2019}.
\newblock \bibinfo{title}{Programming shape using kirigami tessellations}.
\newblock \bibinfo{journal}{Nature Materials} \bibinfo{volume}{18},
 \bibinfo{pages}{999--1004}.
\bibitem[{Coulais et~al.(2018)Coulais, Kettenis and van Hecke}]{Coulais2018}
\bibinfo{author}{Coulais, C.}, \bibinfo{author}{Kettenis, C.},
 \bibinfo{author}{van Hecke, M.}, \bibinfo{year}{2018}.
\newblock \bibinfo{title}{A characteristic length scale causes anomalous size
 effects and boundary programmability in mechanical metamaterials}.
\newblock \bibinfo{journal}{Nature Physics} \bibinfo{volume}{14},
 \bibinfo{pages}{40--44}.
\bibitem[{Czajkowski et~al.(2022)Czajkowski, Coulais, van Hecke and
 Rocklin}]{Czajkowski2022}
\bibinfo{author}{Czajkowski, M.}, \bibinfo{author}{Coulais, C.},
 \bibinfo{author}{van Hecke, M.}, \bibinfo{author}{Rocklin, D.Z.},
 \bibinfo{year}{2022}.
\newblock \bibinfo{title}{Conformal elasticity of mechanism-based
 metamaterials}.
\newblock \bibinfo{journal}{Nature Communications} \bibinfo{volume}{13},
 \bibinfo{pages}{211}.
\bibitem[{Czajkowski and Rocklin(2024)}]{Czajkowski2024}
\bibinfo{author}{Czajkowski, M.}, \bibinfo{author}{Rocklin, D.Z.},
 \bibinfo{year}{2024}.
\newblock \bibinfo{title}{Duality and sheared analytic response in
 mechanism-based metamaterials}.
\newblock \bibinfo{journal}{Physical Review Letters} \bibinfo{volume}{132},
 \bibinfo{pages}{068201}.
\bibitem[{Deshpande et~al.(2001)Deshpande, Fleck and Ashby}]{Deshpande2001}
\bibinfo{author}{Deshpande, V.S.}, \bibinfo{author}{Fleck, N.A.},
 \bibinfo{author}{Ashby, M.F.}, \bibinfo{year}{2001}.
\newblock \bibinfo{title}{Effective properties of the octet-truss lattice
 material}.
\newblock \bibinfo{journal}{Journal of the Mechanics and Physics of Solids}
 \bibinfo{volume}{49}, \bibinfo{pages}{1747--1769}.
\bibitem[{Eringen(1966)}]{Eringen1966}
\bibinfo{author}{Eringen, A.C.}, \bibinfo{year}{1966}.
\newblock \bibinfo{title}{Mechanics of micromorphic materials}, in:
 \bibinfo{editor}{G{\"o}rtler, H.} (Ed.), \bibinfo{booktitle}{Applied
 Mechanics}. \bibinfo{publisher}{Springer}, \bibinfo{address}{Berlin}, pp.
 \bibinfo{pages}{131--138}.
\bibitem[{Gibson and Ashby(1997)}]{Gibson1997}
\bibinfo{author}{Gibson, L.J.}, \bibinfo{author}{Ashby, M.F.},
 \bibinfo{year}{1997}.
\newblock \bibinfo{title}{Cellular Solids: Structure and Properties}.
\newblock \bibinfo{edition}{2nd} ed., \bibinfo{publisher}{Cambridge University
 Press}, \bibinfo{address}{Cambridge}.
\bibitem[{Mao et~al.(2024)Mao, Jin, Mei and Wang}]{Mao2024}
\bibinfo{author}{Mao, C.}, \bibinfo{author}{Jin, J.}, \bibinfo{author}{Mei,
 D.}, \bibinfo{author}{Wang, Y.}, \bibinfo{year}{2024}.
\newblock \bibinfo{title}{Development of kirigami-patterned stretchable tactile
 sensor array with soft hinges for highly sensitive force detection}.
\newblock \bibinfo{journal}{Advanced Sensor Research} \bibinfo{volume}{3},
 \bibinfo{pages}{2400012}.
\bibitem[{Mindlin(1964)}]{Mindlin1964}
\bibinfo{author}{Mindlin, R.D.}, \bibinfo{year}{1964}.
\newblock \bibinfo{title}{Micro-structure in linear elasticity}.
\newblock \bibinfo{journal}{Archive for Rational Mechanics and Analysis}
 \bibinfo{volume}{16}, \bibinfo{pages}{51--78}.
\bibitem[{Nassar et~al.(2020)Nassar, Chen and Huang}]{Nassar2020}
\bibinfo{author}{Nassar, H.}, \bibinfo{author}{Chen, H.},
 \bibinfo{author}{Huang, G.}, \bibinfo{year}{2020}.
\newblock \bibinfo{title}{Microtwist elasticity: A continuum approach to zero
 modes and topological polarization in kagome lattices}.
\newblock \bibinfo{journal}{Journal of the Mechanics and Physics of Solids}
 \bibinfo{volume}{144}, \bibinfo{pages}{104107}.
\bibitem[{Rocklin et~al.(2017)Rocklin, Zhou, Sun and Mao}]{Rocklin2017}
\bibinfo{author}{Rocklin, D.Z.}, \bibinfo{author}{Zhou, S.},
 \bibinfo{author}{Sun, K.}, \bibinfo{author}{Mao, X.}, \bibinfo{year}{2017}.
\newblock \bibinfo{title}{Transformable topological mechanical metamaterials}.
\newblock \bibinfo{journal}{Nature Communications} \bibinfo{volume}{8},
 \bibinfo{pages}{14201}.
\bibitem[{Roko\v{s} et~al.(2019)Roko\v{s}, Ameen, Peerlings and
 Geers}]{Rokos2019}
\bibinfo{author}{Roko\v{s}, O.}, \bibinfo{author}{Ameen, M.M.},
 \bibinfo{author}{Peerlings, R.H.J.}, \bibinfo{author}{Geers, M.G.D.},
 \bibinfo{year}{2019}.
\newblock \bibinfo{title}{Micromorphic computational homogenization for
 mechanical metamaterials with patterning fluctuation fields}.
\newblock \bibinfo{journal}{Journal of the Mechanics and Physics of Solids}
 \bibinfo{volume}{123}, \bibinfo{pages}{119--137}.
\bibitem[{Tang et~al.(2019)Tang, Li, Hong, Yang and Yin}]{Tang2019}
\bibinfo{author}{Tang, Y.}, \bibinfo{author}{Li, Y.}, \bibinfo{author}{Hong,
 Y.}, \bibinfo{author}{Yang, S.}, \bibinfo{author}{Yin, J.},
 \bibinfo{year}{2019}.
\newblock \bibinfo{title}{Programmable active kirigami metasheets with more
 freedom of actuation}.
\newblock \bibinfo{journal}{Proceedings of the National Academy of Sciences}
 \bibinfo{volume}{116}, \bibinfo{pages}{26407--26413}.
\bibitem[{Th{\'e}baut et~al.(2024)Th{\'e}baut, Audoly and Lestringant}]{Thbaut2024}
\bibinfo{author}{Th{\'e}baut, M.}, \bibinfo{author}{Audoly, B.},
 \bibinfo{author}{Lestringant, C.}, \bibinfo{year}{2024}.
\newblock \bibinfo{title}{Effective boundary conditions for second-order
 homogenization}.
\newblock \bibinfo{journal}{Journal of the Mechanics and Physics of Solids}
 \bibinfo{volume}{190}, \bibinfo{pages}{105707}.
\bibitem[{Wang et~al.(2022)Wang, Zhang, Li and You}]{Wang2022}
\bibinfo{author}{Wang, C.}, \bibinfo{author}{Zhang, D.}, \bibinfo{author}{Li,
 J.}, \bibinfo{author}{You, Z.}, \bibinfo{year}{2022}.
\newblock \bibinfo{title}{Kirigami-inspired thick-panel deployable structures}.
\newblock \bibinfo{journal}{International Journal of Solids and Structures}
 \bibinfo{volume}{251}, \bibinfo{pages}{111752}.
\bibitem[{Ye et~al.(2024)Ye, Audoly and Lestringant}]{Ye2024}
\bibinfo{author}{Ye, Y.}, \bibinfo{author}{Audoly, B.},
 \bibinfo{author}{Lestringant, C.}, \bibinfo{year}{2024}.
\newblock \bibinfo{title}{Asymptotic, second-order homogenization of linear
 elastic beam networks}.
\newblock \bibinfo{journal}{Journal of the Mechanics and Physics of Solids}
 \bibinfo{volume}{188}, \bibinfo{pages}{105637}.
\bibitem[{Zheng et~al.(2022)Zheng, Niloy, Celli, Tobasco and
 Plucinsky}]{Zheng2022}
\bibinfo{author}{Zheng, Y.}, \bibinfo{author}{Niloy, I.},
 \bibinfo{author}{Celli, P.}, \bibinfo{author}{Tobasco, I.},
 \bibinfo{author}{Plucinsky, P.}, \bibinfo{year}{2022}.
\newblock \bibinfo{title}{Continuum field theory for the deformations of planar
 kirigami}.
\newblock \bibinfo{journal}{Physical Review Letters} \bibinfo{volume}{128},
 \bibinfo{pages}{208003}.
\bibitem[{Zheng et~al.(2023)Zheng, Niloy, Tobasco, Celli and
 Plucinsky}]{Zheng2023}
\bibinfo{author}{Zheng, Y.}, \bibinfo{author}{Niloy, I.},
 \bibinfo{author}{Tobasco, I.}, \bibinfo{author}{Celli, P.},
 \bibinfo{author}{Plucinsky, P.}, \bibinfo{year}{2023}.
\newblock \bibinfo{title}{Modelling planar kirigami metamaterials as
 generalized elastic continua}.
\newblock \bibinfo{journal}{Proceedings of the Royal Society A: Mathematical,
 Physical and Engineering Sciences} \bibinfo{volume}{479},
 \bibinfo{pages}{20220665}.

\end{thebibliography}
\end{document}